\pdfoutput=1

\documentclass[aip,amsmath,amssymb,reprint]{revtex4-1}

\usepackage[utf8]{inputenc}
\usepackage[T1]{fontenc}
\usepackage{mathptmx}%
\usepackage{graphicx}
\usepackage[colorlinks=true,linkcolor=blue,citecolor=blue,urlcolor=blue]{hyperref}

\newenvironment{tightitemize}{%
 \begin{list}{\labelitemi}{%
  \setlength\leftmargin{\leftmargini}\setlength\labelwidth{\leftmargini}%
  \addtolength\labelwidth{-\labelsep}%
  \setlength\topsep{3pt}\setlength\partopsep{0pt}%
  \setlength\parsep{0pt}\setlength\itemsep{2pt}%
  \def\makelabel##1{\hss\llap{##1}}%
 }%
}{%
 \end{list}%
}

\makeatletter

\newdimen\fm@headinset  \fm@headinset=22\p@
\newdimen\fm@authinset  \fm@authinset=12\p@
\def\frontmatter@abstractwidth{410\p@}%

\def\fm@narrowby#1{\advance\leftskip#1 \advance\rightskip#1 \@totalleftmargin\leftskip}%
\def\fm@narrow{\fm@narrowby\fm@headinset}%

\def\frontmatter@title@above{\addvspace{12\p@}}%
\def\frontmatter@title@format{\LARGE\rmfamily\mdseries\upshape\centering\fm@narrow\parskip\z@skip}%
\def\frontmatter@title@below{\addvspace{18\p@}}%

\def\frontmatter@authorformat{%
 \skip@\@flushglue \@flushglue\z@ plus.3\hsize\relax
 \centering \fm@narrowby\fm@authinset \@flushglue\skip@
 \rmfamily\upshape \advance\baselineskip\p@
}%
\def\@author@parskip{4\p@}%
\def\frontmatter@authorbelow{\addvspace{20\p@}}%
\def\frontmatter@above@affilgroup{\addvspace{6\p@}}%
\def\frontmatter@above@affiliation@script{%
 \skip@\@flushglue \@flushglue\z@ plus.3\hsize\relax
 \centering \fm@narrow \@flushglue\skip@ \addvspace{3\p@}%
}%
\def\frontmatter@above@affiliation{}%
\def\frontmatter@affiliationfont{\small\rmfamily\upshape}%
\def\frontmatter@collaboration@above{}%

\def\adjust@abstractwidth{%
 \dimen@\textwidth \advance\dimen@-\frontmatter@abstractwidth \divide\dimen@\tw@
 \advance\leftskip\dimen@ \advance\rightskip\dimen@
 \@totalleftmargin\leftskip \parindent1em\relax
}%
\def\frontmatter@abstractheading{%
 \begingroup\centering\normalsize\bfseries\abstractname\par\endgroup
 \addvspace{5\p@}%
}%
\def\frontmatter@abstractfont{\adjust@abstractwidth}%
\def\frontmatter@preabstractspace{16\p@}%
\def\frontmatter@postabstractspace{14\p@}%

\def\active@comma{,\penalty-30\relax}%

\def\@separator{\newline}%

\def\@fnsymbol#1{\ensuremath{\ifcase#1\or *\or **\or ***\else\@ctrerr\fi}}%
\def\frontmatter@thefootnote{\@fnsymbol{\csname c@\@mpfn\endcsname}}%
\def\frontmatter@makefnmark{\@textsuperscript{\normalfont\@thefnmark}}%

\def\doauthor#1#2#3{%
 \ignorespaces#1\unskip
 \begingroup #3%
 \@if@empty{#2}{\endgroup{}{}}{\endgroup{\comma@space}{}\frontmatter@footnote{#2}}%
 \@listcomma \space \@listand
}%

\def\section{\@startsection{section}{1}{\z@}%
 {0.8cm \@plus1ex \@minus .2ex}{0.5cm}{\normalfont\small\bfseries\centering}}%
\def\subsection{\@startsection{subsection}{2}{\z@}%
 {.8cm \@plus1ex \@minus .2ex}{.5cm}{\normalfont\small\bfseries\centering}}%
\def\subsubsection{\@startsection{subsubsection}{3}{\z@}%
 {.8cm \@plus1ex \@minus .2ex}{.5cm}{\normalfont\small\bfseries\itshape\centering}}%

\makeatother

\begin{document}

\author{Lorenzo Russotto$^{\dagger}$}
\email[L.R. e-mail: ]{lorenzor@mit.edu}
\affiliation
{Department of Materials Science and Engineering, Massachusetts Institute of Technology, Cambridge, MA, 02139 USA}
\affiliation
{John A. Paulson School of Engineering and Applied Sciences, Harvard University, Cambridge MA, 02138 USA}

\author{Cameron J. Owen$^{\dagger}$}
\affiliation
{Department of Chemistry and Chemical Biology, Harvard University, Cambridge MA, 02138 USA}

\author{Laura Zichi}
\affiliation
{John A. Paulson School of Engineering and Applied Sciences, Harvard University, Cambridge MA, 02138 USA}

\author{Kevin Rossi}
\affiliation{Materials Science and Engineering Department, Delft University of Technology, Delft, 2628 CD, The Netherlands}
\affiliation{Climate Safety and Security center, Delft University of Technology, The Hague, 2511 BL, The Netherlands}

\author{Anders Johansson}
\affiliation
{John A. Paulson School of Engineering and Applied Sciences, Harvard University, Cambridge MA, 02138 USA}

\author{Boris Kozinsky}
\email[B.K. e-mail: ]{bkoz@g.harvard.edu}
\thanks{$^{\dagger}$These authors contributed equally.}
\affiliation
{John A. Paulson School of Engineering and Applied Sciences, Harvard University, Cambridge MA, 02138 USA}
\affiliation
{Robert Bosch LLC Research and Technology Center, Watertown MA, 02472 USA}

\title{Size and composition dependent structure of alloy nano-catalysts}


\begin{abstract}
Supported catalytically active liquid metal solutions (SCALMS) based on Ga--Pt achieve highly efficient single-site Pt catalysis in alkane dehydrogenation reactions, yet the relationship between the structure of Ga--Pt nanoparticles and their composition and size remains unresolved. Using molecular dynamics and a machine-learned force field trained on first-principles data, we map the phase and state of Ga--Pt nanoparticles of three sizes between 1.6--2.7~nm (129, 303, and 597 atoms, respectively) across the full composition range up to the 773~K operating temperature. All compositions and sizes analyzed adopt the same radial compositional distribution, a Pt-enriched core beneath a Ga-rich surface. We rationalize this profile through the interplay of surface energy, mixing enthalpy, configurational entropy, and the finite atomic reservoir of the particle. This segregation reshapes phase behavior: in Ga$_{40}$Pt$_{60}$, core enrichment stabilizes a GaPt$_2$ domain at 2.7~nm rather than the bulk-predicted Ga$_3$Pt$_5$, with the core shifting back toward Ga$_3$Pt$_5$ at 3.8~nm (1936 atoms). In Ga-rich particles, the Ga-enriched outer shells become diffusive well before the Pt-rich core, and at temperatures far below the bulk liquidus. At the surface, Pt remains predominantly isolated within a liquid-like shell up to 30~at.\% Pt. These results show that nanoscale Ga--Pt particles depart systematically from bulk phase behavior, and suggest that SCALMS-like single-site catalytic surfaces could be sustained at Pt contents well above those of conventional SCALMS, identifying particle size as a design variable for liquid-metal catalysts.
\end{abstract}

\maketitle

\raggedbottom

\section{Introduction}
Supported catalytically active liquid metal solutions (SCALMS) are an emerging subclass of dilute alloys where small amounts of highly active transition metal atoms are embedded in a liquid metal matrix host.
The latter generally consists of Ga atoms, while the active metal species varies depending on the application.
The performance of SCALMS including platinum group metals has been explored for the case of alkane dehydrogenation (GaPd for butane \cite{Taccardi2017}, GaPt \cite{Raman2021} and GaRh for propane \cite{Raman2019}, and GaPt for cyclohexane \cite{Sebastian2023}), while earth-abundant metals were considered for alkane oligomerization \cite{Soogard2021} and methane reforming \cite{Wolf2023}.

In all of these applications, SCALMS were found to offer a high yield of desirable conversion to product while being resistant to deactivation mechanisms, such as coking, which often plague heterogeneous catalysts for these reactions \cite{Lian2021, Raman2021}.
SCALMS are thus promising materials to revolutionize a class of industrially relevant reactions, whose market value has been projected to grow by 4.1\%/yr from 2026 to 2035, yielding a total market-share of 18.84 billion USD \cite{Precedence2021}. While SCALMS hold the promise of enabling more efficient alkane up-conversion processes, their improved design is hindered by a knowledge gap. 
It has been challenging to systematically predict or discern the chemical ordering and structure of SCALMS as a function of the active metal atom abundance, nanoparticle size, and temperature.
Several factors determine the complexity of this task. 
The bulk Ga--Pt phase diagram shows the presence of multiple ordered alloys that are on the convex hull, but additional complexity for the experimental systems lies in potential size effects at the nanoscale, which are generally known to drastically influence the phase and chemical ordering of the structures formed.
Moreover, melting temperature generally decreases with particle size, yet gallium displays uniquely complex thermal stability at small sizes \cite{Steenbergen2016}.
Further, impurities may strongly increase the melting point of nanoparticles \cite{Mottet2005}.
Hence, a careful assessment of the nanoscale phase diagram of SCALMS is necessary to foster the rationalization of experimental observation and provide rational design guidelines.

Experimental and computational evidence indicates that platinum group metals, when present in dilute amounts in liquid Ga, are depleted from the outermost surface layer and preferentially reside in the subsurface \cite{Taccardi2017, Grabau2016, Grabau2017, Moritz2025, Lambie2023}. The presence of adsorbates may then induce their migration to the surface, where they act as catalytically active sites~\cite{Bauer2019, Hohner2019}.
Increasing the relative amount of transition metal may further induce alloying into amorphous solid phases \cite{Brack2023}.
Nevertheless, SCALMS structure is rarely analyzed at the atomistic level, since current experimental techniques have a limited resolution.
Additionally, so far Ga--metal interactions have been modeled mostly by means of first-principles calculations, with numerical studies reported in the literature assessing short time- and length-scales \cite{Lambie2023, Payard2021}, which do not allow for a systematic analysis of size and composition effects on the phase stability of SCALMS. Longer timescales have recently become accessible through machine-learned force fields (MLFF), which have been applied to concentration gradients in binary and ternary Ga-based liquid alloys containing Pt \cite{Moritz2024}, to the interfacial dynamics of dilute metal dopants, including Pt, at liquid Ga--vacuum and Ga--oxide interfaces \cite{Steenbergen2025}, and to the formation and stability of GaPt$_2$ and Pt crystals in contact with liquid Ga--Pt \cite{Egger2025}.

Here, building on previous successes of similar approaches~\cite{Zeni2018, Zeni2019, Zeni2021, Owen2023, Owen2023a}, we combine Bayesian active learning for \textit{ab initio} \cite{Vandermause2020} training data collection with an Allegro equivariant machine-learned force field \cite{Musaelian2023} that retains quantum-mechanical accuracy at ML--MD timescales, and systematically characterize Ga--Pt nanoparticles across the full composition range, from Ga$_{10}$Pt$_{90}$ to Ga$_{90}$Pt$_{10}$, and three particle sizes of 1.6, 2.1, and 2.7~nm (129, 303, and 597 atoms, respectively). This range encompasses both the dilute Pt regime directly relevant to SCALMS catalysis and the broader Ga--Pt alloy phase space, mapping the nanoscale phase diagram across its full extent. 
SCALMS catalysts used in reactor studies primarily consist of droplets of order $10^2$--$10^3$ nm in diameter, most of which reside on the external surface of the support \cite{Raman2021, Madubuko2025}. The nanoparticles simulated in this study are thus considerably smaller, but experimentally accessible: surface organometallic chemistry yields amorphous, homogeneously alloyed Ga--Pt nanoparticles of $\sim$1--1.5~nm \cite{Brack2023, Searles2018}, and Pt-rich domains of 2.5--4 nm have been identified within Ga--Pt SCALMS~\cite{Egger2025}. Our nanoparticles therefore model the smallest structural units present in SCALMS, while anticipating a regime in which finite-size effects could be exploited by design.

We establish that a radial segregation profile, in which a Pt-enriched core is surrounded by a Ga-rich outer region, governs nanoparticle structure across all compositions and sizes studied. We identify four thermodynamic contributions that rationalize this pattern and provide a conceptual framework for elemental partitioning in alloy nanoparticles. In Pt-heavy compositions, segregation-driven core enrichment nucleates ordered intermetallic domains: Ga$_{40}$Pt$_{60}$ 2.7~nm nanoparticles form a GaPt$_2$ core, which is a phase shifted from the Ga$_3$Pt$_5$ predicted by the bulk phase diagram at this global stoichiometry. Additional simulations on larger nanoparticles (3.8~nm) at the same composition show the signature of an intermetallic phase closer to Ga$_3$Pt$_5$ as finite-size effects diminish and bulk properties become prominent again in the core. In Ga-rich compositions, shell-resolved median squared displacement analysis reveals a composition-tunable shell-to-core diffusion gradient as temperature increases, a direct structural consequence of the Ga-enriched outer shells, and an overall lower onset of liquid-like mobility across the nanoparticles compared to the melting point predicted by the Ga--Pt phase diagram for the corresponding bulk composition. At the surface, Pt remains predominantly isolated within a liquid-like shell up to 30~at.\% Pt, well beyond the strongly diluted compositions of conventional SCALMS. Together, these findings provide the first systematic atomistic map of alloying in Ga--Pt nanoparticles across the full composition range and multiple sizes, and establish a microscopic basis for the design of size-selected Ga--Pt catalysts.

\begin{figure}[t!]
    \centering
    \includegraphics[width=8cm]{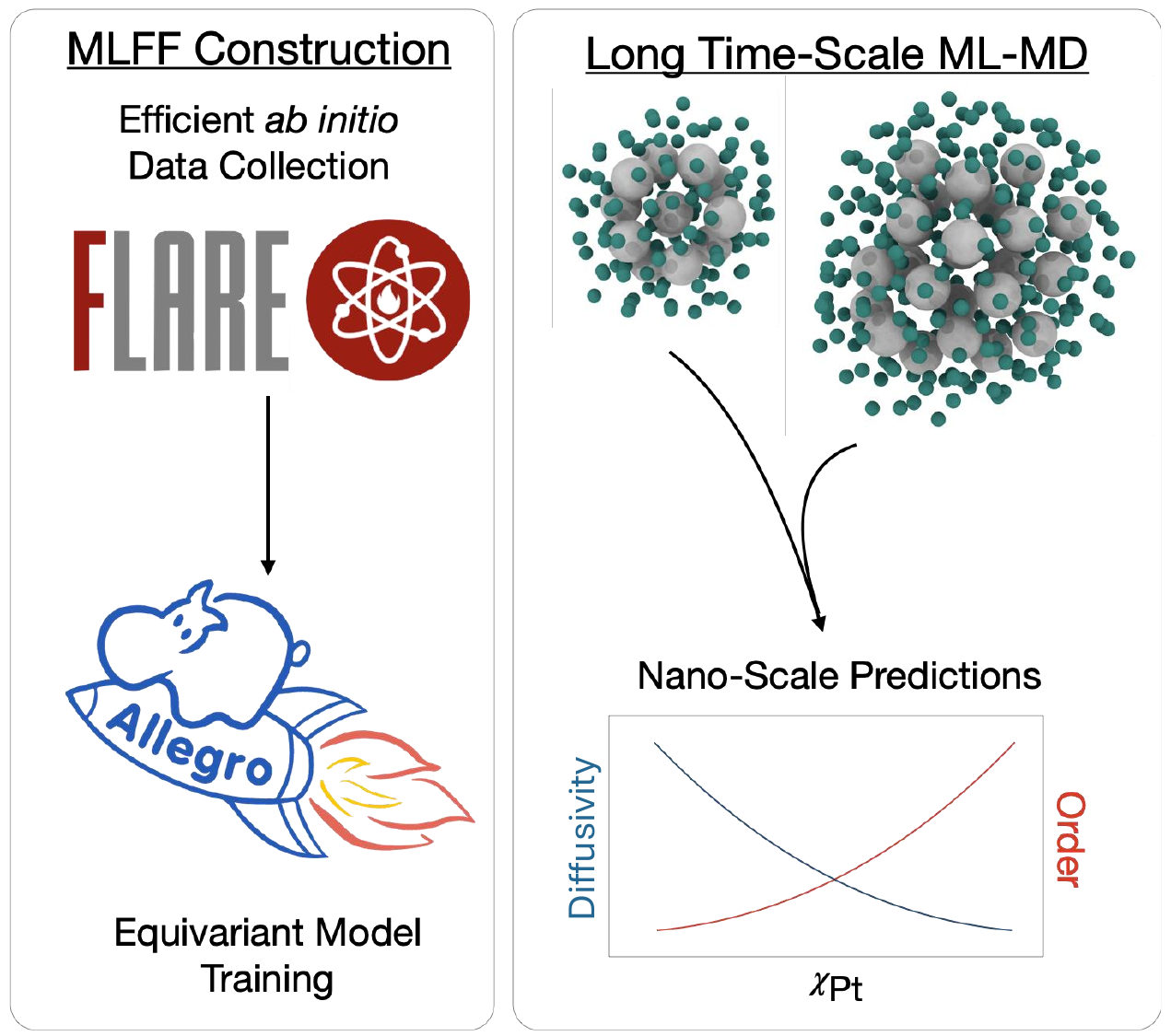}
    \caption{\textbf{Schematic of the workflow employed in this study.} FLARE was used to efficiently generate \textit{ab initio} training data, from which an Allegro MLFF was trained. This model was then validated against DFT to assess its accuracy, then used in long time-scale ML--MD simulations to study the nano-scale alloying behavior of these nanoparticles of catalytic interest.}
    \label{fig:workflow}
\end{figure}

\section{Force Field Training and Validation}
\label{subsec:mlff_train_val}
We trained an Allegro~\cite{Musaelian2023} equivariant force field to describe interatomic interactions in Ga, Pt, and Ga--Pt systems across the compositions and temperature range relevant to SCALMS nanoparticles, following the active learning, training, and validation workflow of Fig.~\ref{fig:workflow}.
\begin{figure*}[t!]
    \centering
    \includegraphics[width=\textwidth]{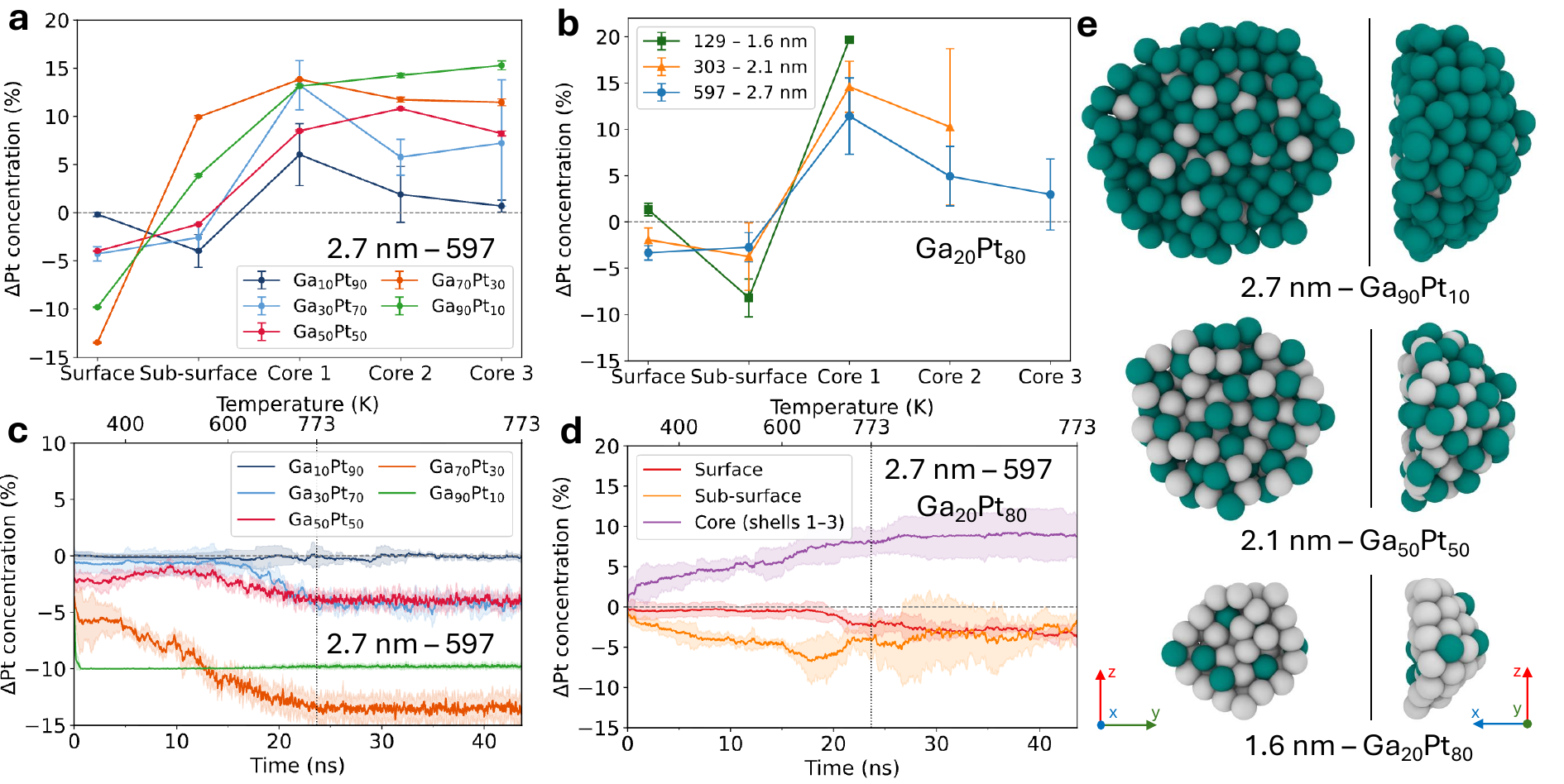}
    \caption{\textbf{Radial elemental segregation in GaPt nanoparticles.}
    \textbf{(a)} Deviation of local Pt concentration from the global stoichiometry ($\Delta$Pt) as a function of shell position, averaged over the last 5~ns of the 773~K equilibration phase, for five representative compositions at 2.7~nm. Positive values indicate Pt enrichment; negative values indicate depletion relative to nominal. Error bars represent the standard deviation across 3 independent replicates.
    \textbf{(b)} Same as (a) for Ga$_{20}$Pt$_{80}$ across all three nanoparticle sizes (1.6, 2.1, and 2.7~nm), showing how the finite atomic reservoir modulates the amplitude of the radial profile.
    \textbf{(c)} Time-resolved $\Delta$Pt in the surface shell during the heating ramp and steady-state equilibration at 773~K, for the same five compositions shown in (a) at 2.7~nm. Pt depletion at the surface builds progressively during heating and reaches a stable plateau at the operating temperature, with amplitude scaling with Ga content.
    \textbf{(d)} Time-resolved $\Delta$Pt for three shells (surface, subsurface, and core) of a 2.7~nm Ga$_{20}$Pt$_{80}$ nanoparticle through the heating ramp and 773~K equilibration, illustrating the development of the full radial segregation profile.
    \textbf{(e)} Cross-sectional renders of 2.7~nm Ga$_{90}$Pt$_{10}$, 2.1~nm Ga$_{50}$Pt$_{50}$, and 1.6~nm Ga$_{20}$Pt$_{80}$ nanoparticles at 773~K, with atoms colored by species, showing the Pt-enriched core and Ga-rich outer region characteristic of all compositions studied.}
    \label{fig:radial_segregation}
\end{figure*}

To construct a training data set of \textit{ab initio} frames, we employed the active learning module of the Fast Learning of Atomistic Rare Events (FLARE) code \cite{Vandermause2020} across a variety of Ga, Pt, and Ga--Pt bulk and nanoparticle (NP) systems. The systems are described in detail in the Supplementary Information (SI) Section~\ref{SI:training_dataset}.
For each frame deemed as high-uncertainty in the active learning workflow, energy, forces, and stress were calculated using DFT at the PBE-D3 level, from which a mapped `effective' 5-body sparse Gaussian process (SGP) surrogate model was trained using the B2 atomic cluster expansion (ACE) descriptor from Drautz \cite{Drautz2019}. 
In total, 3375 frames were deemed as high-uncertainty during the independent, parallel active learning trajectories, from which the master MLFF was trained. These data were then fed into the Allegro equivariant neural network architecture, where a single model was trained. The training set contains a heterogeneous set of local atomic environments, making it representative of Ga, Pt, and Ga--Pt NPs as well as their relevant bulk counterparts. Details of the training procedure are provided in the Methods section~\ref{subsec:database}.
 
Following training, the Allegro model was validated across a set of 55- and 147-atom nanoparticles comprised of Ga, Pt, and Ga--Pt, as well as the complete set of the stable bulk Ga--Pt alloy structures on the convex hull computed at the DFT level of the training set. The model was subsequently deployed in long time- and large length-scale molecular dynamics (ML--MD) simulations.

\section{Results and Discussion}
\label{results}

\subsection{MLFF-Enabled Molecular Dynamics Simulations}
\label{subsec:phase_diagram_solid_liquid}
Following training and validation of our MLFF, we employed it to study the size- and composition-dependent alloying and diffusive behaviors of Ga--Pt NPs of various sizes and concentrations of Pt. 
We consider NPs with diameters of 1.6, 2.1, and 2.7~nm, corresponding to nanoclusters containing 129, 303, and 597 atoms, respectively, across the full composition range from Ga$_{10}$Pt$_{90}$ to Ga$_{90}$Pt$_{10}$ in steps of 10\%. In the ML--MD routine, we anneal the GaPt NPs from 300~K to the operating temperature of 773~K \cite{Egger2025, Raman2023, Madubuko2025} at a heating rate of 20~K/ns, equilibrate for 20~ns at the operating temperature, and finally quench back down to 300~K at the same rate. Studies of bimetallic nanoalloys of comparable size have shown that the chemical ordering is reliably captured at heating and cooling rates of this order, with the value chosen here providing a good tradeoff between computational cost and onset of kinetic effects~\cite{Rossi2018}. Consistently, the segregation profiles reported here reach a stable plateau well within the 20~ns equilibration window (Fig.~\ref{fig:radial_segregation}c,d).

This protocol allows us to systematically explore the thermodynamically accessible structural phases of each composition and size across the relevant temperature range. For the study of the shell-resolved gradient in diffusion onset at high Ga content (Fig.~\ref{fig:melting}), we performed additional heating simulations between 50~K and 773~K for compositions containing 80\% or more Ga, with the same temperature change rate of 20~K/ns, to comprehensively probe the onset of diffusive behavior in the outer Ga-rich shells arising at temperatures around 300~K.

\subsection{Radial Elemental Segregation Governs Ga--Pt Nanoparticle Structure}
\label{subsec:segregation}

To characterize the radial elemental distribution within equilibrated Ga--Pt nanoparticles, we assign atoms to concentric shells using OVITO's surface mesh algorithm~\cite{ovito}, applied iteratively to the remaining interior atoms at each step. We track the average Pt concentration within each shell over the last 5~ns of the equilibrated high-temperature phase as a function of composition and nanoparticle size (Fig.~\ref{fig:radial_segregation}).

A robust and consistent pattern emerges across all compositions studied: the core shells are systematically enriched in Pt relative to the nominal bulk composition, while the surface shells are depleted in Pt and correspondingly enriched in Ga (Fig.~\ref{fig:radial_segregation}a). This layered elemental profile featuring a Pt-rich interior transitioning to a Ga-rich outer region is a universal structural feature of Ga--Pt nanoparticles, independent of composition. The amplitude of the core-to-surface concentration difference increases with Ga content and is most pronounced in the smallest (1.6~nm) particles, where the per-shell deviations from the nominal composition are largest due to more pronounced size effects and a consequently limited reservoir of atoms in the nanocluster. As particle size grows to 2.1 and 2.7~nm, the amplitude of the deviation decreases progressively, with each shell's local composition approaching more closely the global stoichiometry (Fig.~\ref{fig:radial_segregation}b).

The segregation profile develops as the nanoparticle is heated and reaches steady-state by the end of the high-temperature phase (Fig.~\ref{fig:radial_segregation}c,d). Tracking the surface shell $\Delta$Pt across the heating ramp reveals a composition-dependent onset: Ga-rich nanoparticles begin depleting Pt from the surface at lower temperatures, and reach larger steady-state deviations from nominal composition than Pt-rich particles, which retain surface compositions closer to their nominal values throughout (Fig.~\ref{fig:radial_segregation}c). The shell-resolved picture for Ga$_{20}$Pt$_{80}$ shows the complementary process: as Pt is expelled from the surface and sub-surface, it accumulates in the core, whose $\Delta$Pt rises monotonically until a stable enrichment is reached (Fig.~\ref{fig:radial_segregation}d). For all combinations of size and composition studied, the profile stops evolving well within the 20~ns equilibration window. The physical origins of these trends are discussed in the following section.

\begin{figure*}[tp!]
    \centering
    \includegraphics[width=\textwidth,height=0.66\textheight,keepaspectratio]{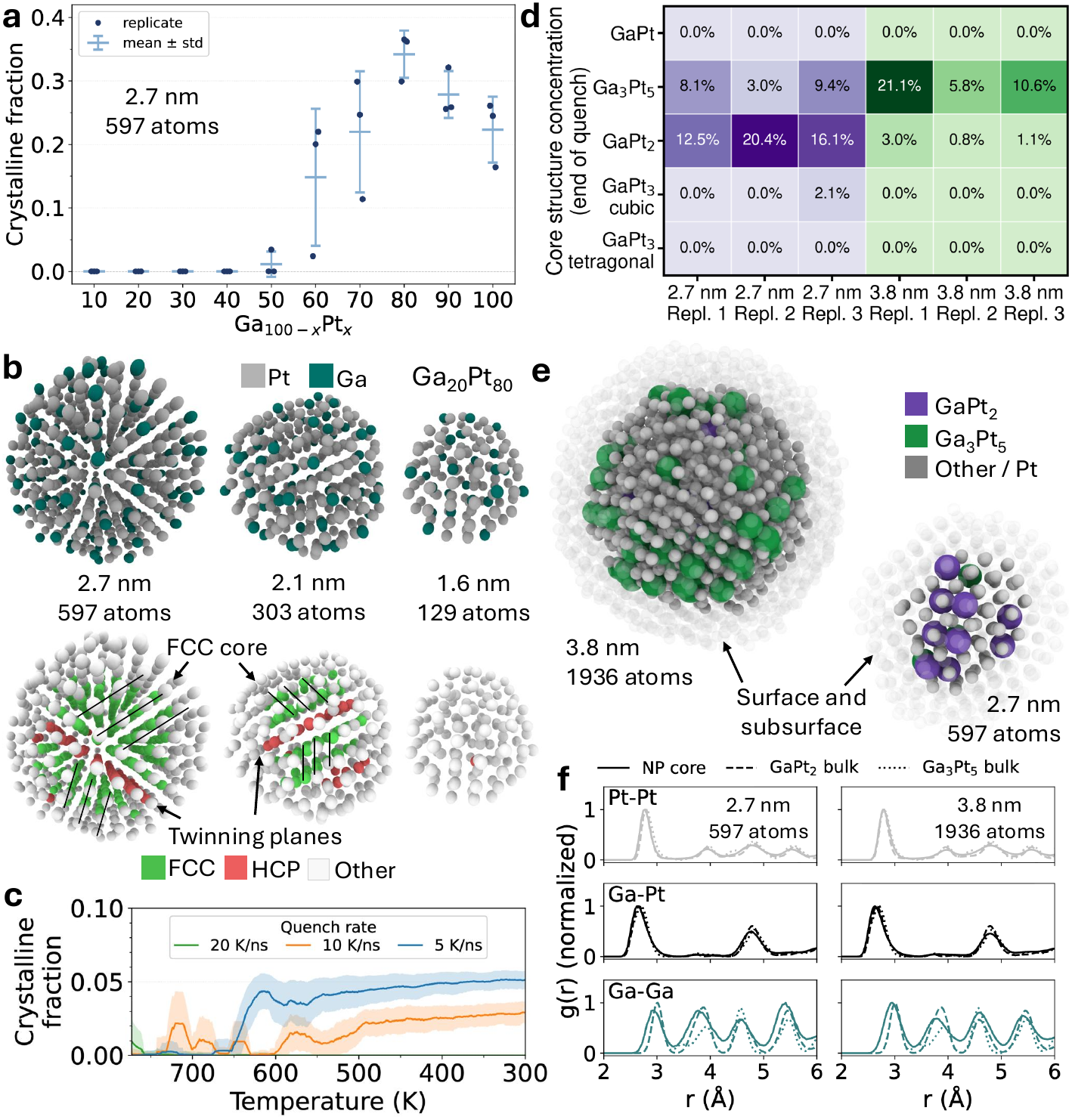}
    \caption{\textbf{Core structure and chemical ordering in GaPt nanoparticles.}
    \textbf{(a)} Crystalline fraction (atoms classified FCC, HCP or BCC by PTM, as a fraction of all atoms) against composition for 2.7~nm (597-atom) nanoparticles, extended to pure Pt, averaged over the last 5~ns of the quench. Individual replicates (filled circles) and mean $\pm$ standard deviation are shown. Ordering sets in between $x = 50$ and $x = 60$ and peaks at $x = 80$; the decline at $x = 90$ and $x = 100$ is kinetic in origin, as the most Pt-rich particles lack the mobility to fully reorganize at temperatures between 300--773~K.
    \textbf{(b)} Ga$_{20}$Pt$_{80}$ nanoparticles at 2.7, 2.1, and 1.6~nm (597, 303, and 129 atoms), colored by species (top; Pt, gray; Ga, teal) and by local structural phase from PTM analysis (bottom; FCC, green; HCP, red; other, white). The FCC core and twinning planes are annotated; the 1.6~nm particle retains a disordered core at a 20~K/ns quench rate.
    \textbf{(c)} Crystalline fraction versus temperature during the quench of that 1.6~nm Ga$_{20}$Pt$_{80}$ nanoparticle in panel (b) at 20, 10, and 5~K/ns. The 20~K/ns protocol produces no ordered core, while lower quenching rates allow for nucleation of crystalline domains.
    \textbf{(d)} Density unsupervised classifier (DUC) assignment of core environments in Ga$_{40}$Pt$_{60}$ trajectories at 2.7~nm (597 atoms) and 3.8~nm (1936 atoms). Columns are individual replicates, rows the ordered label phases, with concentrations measured over the steady-state and quench phases of the trajectories. GaPt$_2$ dominates the 2.7~nm cores and Ga$_3$Pt$_5$ the 3.8~nm ones; GaPt and the GaPt$_3$ polymorphs remain at or near zero throughout.
    \textbf{(e)} A 3.8~nm (1936-atom) and a 2.7~nm (597-atom) nanoparticle colored by DUC label: GaPt$_2$ (purple), Ga$_3$Pt$_5$ (green), and other (gray). The ``other'' class covers the surface and subsurface, absent from the bulk reference set, and core Pt atoms, since only Ga environments are considered in this analysis.
    \textbf{(f)} Partial radial distribution functions of the nanoparticle core (solid; pair centers are the atoms below the subsurface, neighbors all atoms) against the bulk GaPt$_2$ (dashed) and Ga$_3$Pt$_5$ (dotted) references at 300~K, for 2.7~nm (left) and 3.8~nm (right), averaged over the last 5~ns of the quench of one replicate. The Pt--Pt (gray) and Ga--Pt (black) correlations cannot separate the two phases; the Ga--Ga correlation (teal) is the fingerprint, and on that channel the 2.7~nm core closely follows GaPt$_2$ while the 3.8~nm core moves toward Ga$_3$Pt$_5$.}
    \label{fig:core_structure}
\end{figure*}

\subsection{Physical Origins of Elemental Segregation}
\label{subsec:segregation_physics}

The radial segregation profile observed in the data can be rationalized within a thermodynamic framework involving four contributions, each offering a conceptual handle on the observed patterns, and finds confirmation in multiple experimental and computational studies present in the literature.

The substantially lower surface energy of Ga relative to Pt~\cite{Tyson1977, Vitos1998, Tran2016} provides a thermodynamic drive for Ga to occupy the outermost shells and minimize the total surface free energy, driving Ga atoms to enrich the surface. Consistent with this picture, combined XPS and simulation studies of liquid Ga--Pt alloys report a Pt concentration gradient with Ga enriched at the surface \cite{Moritz2024}, and operando XPS during propane dehydrogenation at 800~K finds the near-surface Pt concentration below the nominal bulk value \cite{Moritz2025}, in line with earlier observations of Pt surface depletion in dilute liquid Ga--Pt \cite{Grabau2016}. The strongly negative enthalpy of formation of Ga--Pt ($\Delta_\text{f}H^\circ(\text{GaPt}) = -69.5$~kJ/mol~\cite{Anres1996}) acts in the opposing direction, stabilizing chemical mixing: it reflects a preference for unlike-pair bonding corroborated by the bulk Ga--Pt phase diagram, where numerous line compounds (e.g.\ Ga$_6$Pt, Ga$_7$Pt$_3$, GaPt, GaPt$_2$, GaPt$_3$) span a majority of the composition range~\cite{Okamoto2007}, and sustains the intermetallic environments observed in the nanoparticle core (Section~\ref{subsubsec:intermetallic_core}). Configurational entropy provides a third contribution: its free-energy weight, $-T\Delta S_\text{config}$, grows with temperature and favors compositional disorder. Finally, the finite size of the nanoparticle imposes a global mass-conservation constraint absent in semi-infinite surfaces: the total Ga inventory is fixed, so enrichment of the surface necessarily depletes the core and shifts the shared chemical potential until the constraint is satisfied. Because the surface-to-volume ratio grows as the particle shrinks, a given surface enrichment draws on a proportionally smaller interior, steepening the radial gradient in the smallest particles, as seen in Fig.~\ref{fig:radial_segregation}b.

The resulting layered structure comprising a Ga-rich surface and a Pt-rich core is directly analogous to the oscillatory segregation established in the literature for Pt--Ni nanoparticles~\cite{Wang2005}, where a similar interplay of surface energy mismatch and mixing thermodynamics had been identified, and to the Ga surface stratification observed by angle-resolved XPS and AIMD in liquid Pd--Ga alloys \cite{Grabau2017}. The present framework is consistent with and extends this picture to Ga--Pt nanoparticles across the entire composition spectrum and three sizes relevant for catalysis. These four thermodynamic driving forces together offer a conceptual lens through which the observed segregation patterns can be interpreted and future quantitative models of elemental partitioning in metal alloy nanoparticles can be constructed. We note that these profiles arise in clean, adsorbate-free particles that are the subject of this study: strongly binding adsorbates such as CO are known to draw Pt toward the surface of Ga--Pt nanoalloys \cite{Hohner2019}, and Ga oxide shells become enriched in Pt \cite{Grabau2016, Carl2024}, so that under reactive or oxidizing conditions the segregation direction identified here may be attenuated or locally reversed. Two structural consequences of this segregation are the focus of the sections that follow: the formation of Pt-enriched crystalline domains in the nanoparticle core, and the composition-dependent onset of diffusivity in the different shells of the nanoparticle.

\subsection{Core Structure and Chemical Ordering}
\label{subsec:core_structure}

\subsubsection{Pt-Rich Nanoparticles Form Crystalline FCC-Like Cores}

Among the compositions studied, those with high Pt content (Ga$_{10}$Pt$_{90}$ through Ga$_{40}$Pt$_{60}$) are capable of forming and sustaining long-range crystalline order in the nanoparticle core (Fig.~\ref{fig:core_structure}a), as the Pt-rich matrix provides the cohesive energy necessary to support FCC-like ordering at 773~K. We identify these crystalline domains via polyhedral template matching (PTM) analysis~\cite{Larsen2016} (see Methods section~\ref{methods:ptm}).

Upon annealing from the initially amorphous state, Pt-heavy ($\ge$70\% Pt) compositions reorganize into FCC-ordered solid solutions, with sparse Ga atoms distributed throughout the Pt matrix. This behavior is consistent with the known FCC equilibrium phase of bulk Pt, and reflects the fact that at these compositions Ga atoms are insufficiently abundant in the core to disrupt the long-range order of the Pt lattice. Conversely, sufficient Ga incorporation is known experimentally to suppress this order, converting highly crystalline Pt nanoparticles into homogeneously alloyed, amorphous Ga--Pt clusters~\cite{Brack2023}; consistently, close-packed order is no longer detected once the Pt content falls below 60\% (Fig.~\ref{fig:core_structure}a). Notably, the crystalline fraction peaks at $x = 80$. The decline at $x = 90$ and $x = 100$ is hypothesized to be kinetic in origin: the most Pt-rich particles lack the thermal energy and, consequently, the mobility to fully reorganize from the initial amorphous configuration at 773~K. This prevents the nucleation of a complete FCC domain at this temperature for a predominantly Pt cluster. FCC domain formation is size-dependent: 2.7 and 2.1~nm trajectories consistently crystallize across the Ga$_{10}$Pt$_{90}$ through Ga$_{30}$Pt$_{70}$ range, while 1.6~nm particles retain non-crystalline cores throughout. HCP stacking faults coexist between FCC domains in the larger particles (Fig.~\ref{fig:core_structure}b). Because FCC and HCP differ only in close-packed stacking sequence, such faults are readily trapped during rapid crystallization of the core, a common consequence of kinetic trapping in nanocluster solidification~\cite{Baletto2005}.

The behavior of 1.6~nm particles reveals a kinetic dimension to this size dependence. Additional simulations at reduced quench rates (10~K/ns and 5~K/ns) confirm that ordered, albeit small, FCC cores do form in Ga$_{10}$Pt$_{90}$ and Ga$_{20}$Pt$_{80}$ 1.6~nm NPs (Fig.~\ref{fig:core_structure}c), but only when the system is given sufficient time to nucleate during cooling. At the standard 20~K/ns rate, the quench passes through the crystallization temperature faster than the nucleation timescale, locking the core atoms into a glassy state. This rate sensitivity is a direct consequence of the reduced cooperative volume available for nucleation at this size: the finite atomic reservoir leaves little margin between the critical nucleus size and the total interior volume, raising the effective nucleation barrier relative to larger particles, where the Pt-rich interior provides a larger volume for spontaneous ordering. Notably, crystallization is strongly suppressed at the fastest quench: the crystallized fraction is essentially zero at 20~K/ns, rising to roughly 3\% at 10~K/ns and 5\% at 5~K/ns, with each curve plateauing as the cluster cools through the crystallization range (Fig.~\ref{fig:core_structure}c). That slower cooling yields more order identifies the limited core crystallinity as primarily kinetic in origin: at the fastest rate the quench outruns nucleation and growth. While the small absolute fractions are consistent with the surface-dominated atom budget of a 1.6~nm (129-atom) cluster, these data do not establish an intrinsic finite-size ceiling on core ordering.

A direct consequence of Ga surface segregation is that the resulting crystalline cores are enriched in Pt well beyond the nominal composition. The enrichment deepens with increasing Ga content: as more Ga migrates to the surface, the local stoichiometry of the crystalline core is pushed progressively above the nominal bulk value (Fig.~\ref{fig:radial_segregation}a).

\begin{figure*}[t!]
    \centering
    \includegraphics[width=\textwidth]{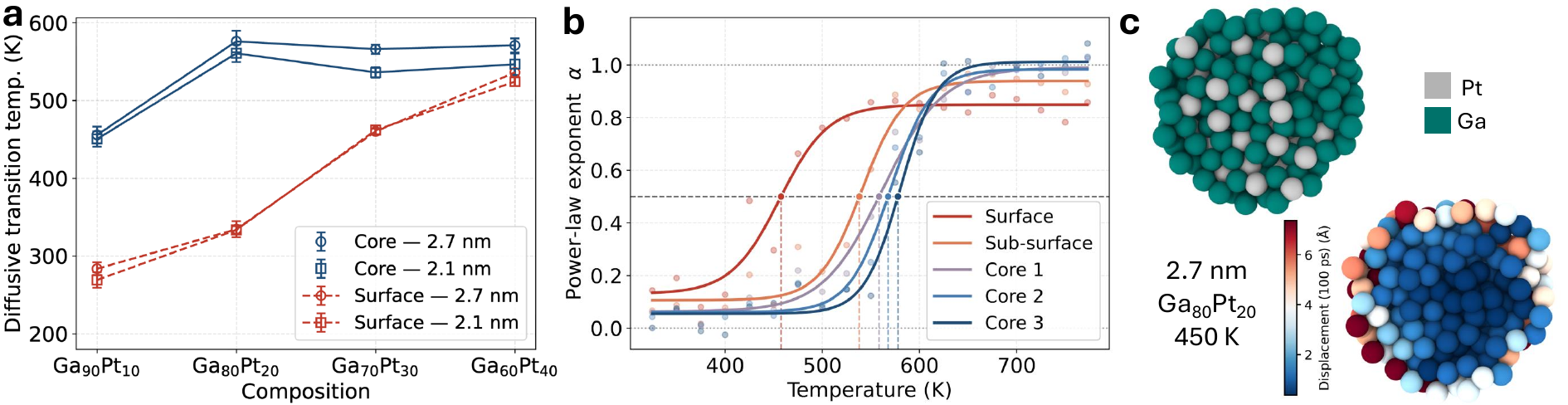}
    \caption{\textbf{Shell-resolved atomic mobility in Ga-rich GaPt nanoparticles.}
    \textbf{(a)} Shell-resolved onset temperature for diffusive behavior as a function of composition, from Ga$_{90}$Pt$_{10}$ to Ga$_{60}$Pt$_{40}$, for 2.7~nm (circles) and 2.1~nm (squares) nanoparticles. The onset is the temperature at which the fitted power-law exponent $\alpha$ crosses 0.5, midway between caged ($\alpha = 0$) and Fickian ($\alpha = 1$) motion. The surface shell (red, dashed) reaches the diffusive regime well below the innermost core shell (blue, solid) at every composition. The separation is widest at Ga$_{80}$Pt$_{20}$ (242~K for 2.7~nm, 227~K for 2.1~nm) and narrows with increasing Pt to 35~K and 22~K respectively at Ga$_{60}$Pt$_{40}$. Markers are the mean of three independent replicates; error bars are the standard error of the mean, or the propagated fit uncertainty where larger.
    \textbf{(b)} Power-law exponent $\alpha$ against temperature for each concentric shell of a single 2.7~nm Ga$_{70}$Pt$_{30}$ nanoparticle, with Boltzmann sigmoid fits. Filled circles mark where each fit crosses $\alpha = 0.5$ (the quantity plotted in (a)) and dotted lines mark $\alpha = 0$ and $\alpha = 1$. The crossing moves to higher temperature from surface to core, from 458~K to 578~K, a 120~K span across five shells.
    \textbf{(c)} A 2.7~nm Ga$_{80}$Pt$_{20}$ nanoparticle at 450~K, rendered by species (top; Pt gray, Ga teal) and in cross-section by the absolute displacement of each atom over a 100~ps interval (bottom). Mobility is confined to the outermost atoms, while the interior stays essentially immobile at this temperature.}
    \label{fig:melting}
\end{figure*}

\subsubsection{Ga$_{40}$Pt$_{60}$ Nanoparticles Nucleate a GaPt$_2$ Intermetallic Domain}
\label{subsubsec:intermetallic_core}

In Ga$_{40}$Pt$_{60}$, segregation drives the core across a bulk phase boundary. With the surface and subsurface shells removed, the core reaches an average Pt concentration of 70.6~$\pm$~2.3\% over the last 5~ns of the quench, close to the stoichiometry of GaPt$_2$ (Ga$_{33}$Pt$_{67}$), a stable intermetallic on the GaPt convex hull~\cite{Okamoto2007}. This is more Pt-rich than Ga$_3$Pt$_5$ (Ga$_{37.5}$Pt$_{62.5}$), the phase expected at the nominal Ga$_{40}$Pt$_{60}$ composition, and it signals that the nanoparticle core has been shifted away from the bulk-predicted stoichiometry into the neighboring intermetallic region by the elemental segregation.
GaPt$_2$ and Ga$_3$Pt$_5$ are both FCC-like, so structural classification via PTM alone cannot separate them. We therefore turn to the density unsupervised classifier (DUC)~\cite{Ding2025}, a structure identification method which uses clustering of atomic environment descriptors to assign the local environments to an ordered reference phase (see Methods section~\ref{methods:duc}), and compare its verdict with partial radial distribution functions (pRDF). In the 2.7~nm nanoparticles the classified core environments are assigned predominantly to GaPt$_2$, which leads Ga$_3$Pt$_5$ in every replicate (Fig.~\ref{fig:core_structure}d,e). The pRDFs agree; while the Pt--Pt and Ga--Pt correlations are nearly indistinguishable between the two candidate phases, the Ga--Ga correlation separates them, and on that channel the 2.7~nm core follows the GaPt$_2$ reference more closely than Ga$_3$Pt$_5$ (Fig.~\ref{fig:core_structure}f). For this reason, Ga--Ga descriptors are also used in the DUC analysis to discern the two phases since Ga--Pt and Pt--Pt radial distributions are so similar between the phases.
This phase stabilization is a direct nanoscale consequence of the segregation established in the preceding sections. The finite atomic reservoir of the nanoparticle, together with the thermodynamic driving force for Ga surface migration, concentrates Pt in the core until the local stoichiometry crosses into the stability field of a neighboring ordered phase. Ga$_{40}$Pt$_{60}$ thus shows how nanoscale boundary conditions reshape the effective phase behavior of an alloy beyond what its nominal composition alone would predict. A similar decoupling between local and global composition has been reported experimentally in Ga--Pt SCALMS, where GaPt$_2$ forms in Pt-rich regions of catalysts whose nominal composition is strongly Ga-rich~\cite{Egger2025}; here, the local enrichment arises instead from segregation and finite-size effects. Particle size modulates the observed phase shift. In 3.8~nm Ga$_{40}$Pt$_{60}$ nanoparticles of the same composition the DUC phase assignment inverts, with Ga$_3$Pt$_5$ becoming the leading ordered environment and GaPt$_2$ persisting only as a minority (Fig.~\ref{fig:core_structure}d,e); the core Ga--Ga pRDF shifts away from the GaPt$_2$ reference accordingly (Fig.~\ref{fig:core_structure}f) and sits between the two phases, as expected for a curve averaged over all core environments, of which the ordered Ga$_3$Pt$_5$ domain is only a fraction. The core Pt concentration drops to 66.4\%~$\pm$~0.5\% across the three replicates, from 70.6\% at 2.7~nm, toward the 62.5\% of Ga$_3$Pt$_5$. Although the nominal core stoichiometry is still close to GaPt$_2$, we note that the core in which it is measured also includes unidentified domains that are not assigned to Ga$_3$Pt$_5$ and may thus be locally enriched in Pt. Nevertheless, the direction is clear: the larger 3.8~nm core sits closer to the bulk-predicted Ga$_3$Pt$_5$ than the 2.7~nm core does. As the surface-to-volume ratio drops and the finite-reservoir constraint relaxes, curvature-driven enrichment weakens and the core composition drifts back toward the bulk phase diagram, a size-dependent recovery from nanoscale-dominated toward bulk-like phase behavior.

\begin{figure*}[t!]
    \centering
    \includegraphics[width=\textwidth]{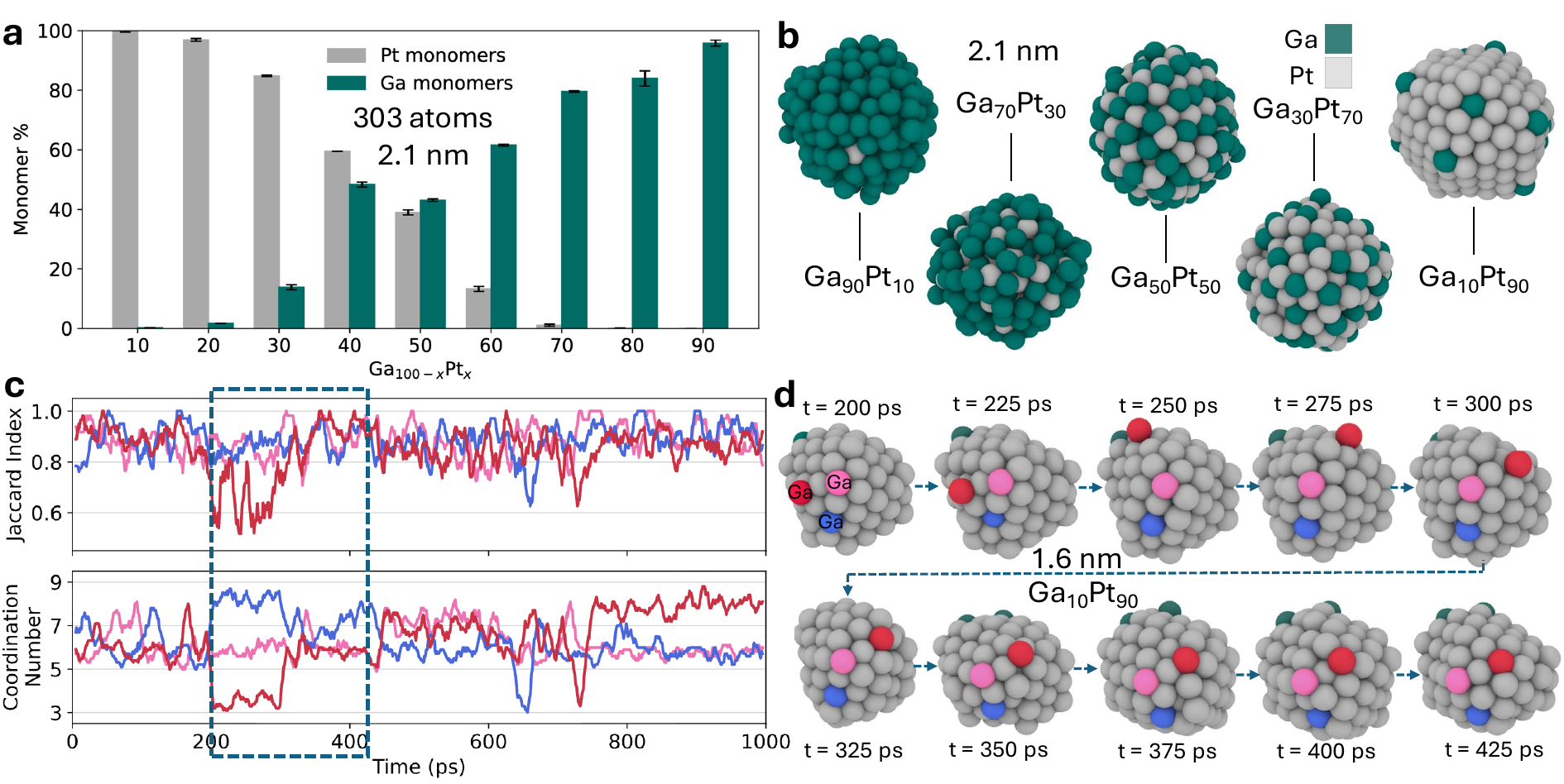}
    \caption{\textbf{Surface ensemble distribution and dynamics of surface monomers in Ga--Pt nanoparticles.}
    \textbf{(a)} Monomer fraction of surface ensembles for Pt (gray) and Ga (teal) as a function of composition (Ga$_{100-x}$Pt$_x$) for 2.1~nm nanoparticles at 773~K. A closely similar trend is observed at 1.6~nm and 2.7~nm. At both composition extremes the minority species populates the surface almost entirely as isolated monomers. Error bars are standard deviations across $n=3$ replicates.
    \textbf{(b)} Surface renders of 2.1~nm nanoparticles from Ga$_{90}$Pt$_{10}$ to Ga$_{10}$Pt$_{90}$, with atoms colored by species (Pt, gray; Ga, teal), showing the minority element dispersed across the surface at either extreme, and the intermetallic character of the nanoparticle surfaces throughout the composition spectrum.
    \textbf{(c)} Dynamics of three surface Ga monomers in a 1.6~nm Ga$_{10}$Pt$_{90}$ nanoparticle at 773~K, tracked over 1~ns. Top: neighbor stability, defined as the Jaccard index between neighbor lists (all atoms within 3.5~\AA) in consecutive frames (1~ps intervals). Bottom: coordination number of the same three atoms. Both curves are 10~ps rolling means. The blue dashed box marks the 200--425~ps window rendered in (d).
    \textbf{(d)} Snapshots of that nanoparticle at 25~ps intervals through the highlighted window, from $t = 200$ to $t = 425$~ps. The three tracked Ga atoms are colored to match (c), illustrating anchoring versus mobility.}
    \label{fig:surface}
\end{figure*}

\subsection{Elemental Segregation Governs Shell-Resolved Onset of Diffusivity}
\label{subsec:melting}

The Ga-rich nanoparticles (Ga$_{90}$Pt$_{10}$ through Ga$_{60}$Pt$_{40}$) enter the diffusive regime below the 773~K operating temperature, enabling temperature-dependent characterization of shell-resolved atomic mobility. Here, atomic mobility is the appropriate observable for phase behavior. The nanoparticles are initialized as amorphous clusters and remain so throughout the solid phase; hence, long-range order parameters are ineffective in detecting the melting transition. The clusters are also small enough that the latent heat is too small to produce a detectable caloric signature. The energy signature is further weakened because the nanoparticles pass from a solid-like glass to a diffusive state heterogeneously, rather than through a sharply defined melting event, with the outer shells entering the diffusive regime before the inner core, as shown in Fig.~\ref{fig:melting} and described below. Shell-core melting is a known phenomenon in nanoparticles \cite{Foster2019, Kuntova2008, Huang2013}. For these reasons, we find that shell-resolved onset of diffusive behavior is a more sensitive and physically meaningful metric for phase behavior in these Ga--Pt nanoparticles than caloric or structural signatures.

We compute the median squared displacement (MedSD) for atoms assigned to each concentric shell using the same OVITO-based shell assignment described in Section~\ref{subsec:segregation}, sampled at regular 25~K intervals along the heating ramp. Atomic mobility in each shell is assessed from the slope of the log-log MedSD versus time interval: in Fickian diffusion, a slope approaching unity indicates diffusive, liquid-like motion, while a substantially sub-unity slope indicates solid-like confinement (see SI Section~\ref{SI:ficks_law}). This slope provides a direct measure of whether atoms in a given shell are dynamically confined or freely diffusing, making it a sensitive structural probe of the local solid- or liquid-like character across the radial profile.

Repeating this measurement at 25~K intervals along the ramp yields $\alpha(T)$ for each shell, which rises sigmoidally from caged to diffusive motion. Fig.~\ref{fig:melting}b shows these curves for a representative 2.7~nm Ga$_{70}$Pt$_{30}$ particle and makes explicit how the onset temperatures are extracted: each shell is fitted to a Boltzmann sigmoid, and its diffusive onset is read off where the fit crosses $\alpha = 0.5$, midway between caged and Fickian diffusion (see SI Section~\ref{SI:boltzmann_fitting} for details). The crossings advance monotonically from surface to core, spanning 120~K across the five shells. A shell-resolved Lindemann index computed on the same trajectories reproduces these onsets ($r = 0.975$, mean deviation 19~K) and preserves the shell ordering, so the gradient does not hinge on the choice of diffusive criterion (see SI Section~\ref{SI:lindemann}). Fig.~\ref{fig:melting}c visually shows the same gradient for a 2.7~nm Ga$_{80}$Pt$_{20}$ particle at 450~K, with atoms colored by their individual displacements over a 100-ps window: the outer shell is highly fluxional, while the inner shells remain largely frozen in place for this composition at this temperature.

Fig.~\ref{fig:melting}a compiles these onset temperatures across compositions for 2.1 and 2.7~nm nanoparticles, revealing a clear composition-dependent shell-to-core gradient: the outermost shells enter the diffusive regime before the inner core at every Ga-rich composition. This pattern reflects two compounding effects rooted in the segregation profile established in the preceding sections. First, surface and sub-surface atoms are inherently undercoordinated relative to interior atoms, lowering the energetic cost of atomic rearrangement and thus raising their mobility. Second, these outer shells are Ga-enriched (a structural consequence of segregation), and elemental Ga becomes mobile far below Pt ($T_\text{melt}^\text{bulk, Ga}$ = 303~K versus $T_\text{melt}^\text{bulk, Pt}$ = 2041~K). Reduced coordination and Ga-rich local chemistry combine to make the outer shells more mobile than the Pt-enriched core, and their earlier entry into the diffusive regime follows directly.

Fig.~\ref{fig:melting}a also makes the compositional trend explicit. The surface onset temperature rises with Pt content, whereas the core onset is less sensitive to global composition. What we observe is a stiffening of the surface as Pt is added, as opposed to the reverse mechanism that would imply a softening of the core. This asymmetry follows directly from segregation. Because Pt concentrates in the core regardless of the global stoichiometry, the core retains Pt atoms that stabilize it and enhance its resistance to diffusion. The surface, by contrast, tracks the global composition more closely: added Pt is increasingly expressed at the outer shells once the core is saturated, raising the surface onset toward the core value and closing the shell-to-core gap. The convergence at Ga$_{60}$Pt$_{40}$ is the point at which the surface can no longer remain appreciably more Ga-rich than the core, and the radial composition contrast that drives the gradient vanishes.

Overall, at the nanoscale dimensions that are the subject of this study, the diffusive onset of the particle as a whole is strongly depressed relative to the bulk melting temperature at the same overall composition, a finite-size effect driven by the large surface-to-volume ratio and well established for nanoscale systems~\cite{Buffat1976, Vanteijlingen2020}. This depression should be distinguished from the behavior of pure Ga clusters, which can melt well above the bulk melting point owing to ordered, partially covalent structures~\cite{Breaux2003, Pyfer2014, Steenbergen2016}. In the Ga-rich alloys studied here, the particles remain amorphous throughout heating, suggesting that the Pt solute suppresses such ordering, in line with the strong disruption of local order in liquid Ga surfaces induced by even a single dopant atom~\cite{Steenbergen2025mh}.

\subsection{Catalytic Surface Evolution}

We analyzed the surface evolution of Ga--Pt nanoparticles to identify the features most relevant for catalysis, examining the distribution of surface ensembles for Ga and Pt across the full composition range and all three particle sizes. Fig.~\ref{fig:surface}a reports the monomer fraction of surface ensembles for each species in the 2.1~nm NPs at the operating temperature. The same trend holds at 1.6~nm and 2.7~nm, shifted so that larger particles stay monomeric to higher Pt content (Table~\ref{SI:tab:pt_monomers}). At both extremes of the composition spectrum, the minority element populates the surface predominantly as isolated monomers, an ensemble type strongly associated with catalytic activity in bimetallic systems~\cite{Kyriakou2012, Owen2024, Chang2023}.

The representative snapshots in Fig.~\ref{fig:surface}b show that compositions equidistant from Ga$_{50}$Pt$_{50}$ reach this monomeric limit through opposite physical regimes. In Ga-rich NPs, Ga dominates a liquid, highly fluxional shell while the minority Pt is driven into the subsurface, leaving isolated Pt atoms dispersed in a liquid Ga matrix --- precisely the structural picture invoked to explain the high catalytic efficiency of SCALMS, where activity is attributed to single Pt atoms exposed at a dynamic liquid-metal/gas interface~\cite{Taccardi2017, Hohner2019, Bauer2019}. Our force field is consistent with this experimentally established active-site geometry and resolves systematically how it evolves with composition (Fig.~\ref{fig:surface}a,b). In Pt-rich NPs the same monomeric dispersion arises by the inverse mechanism: isolated Ga atoms segregate onto the surface and are locked within a rigid, solid-like Pt matrix able to form ordered \{111\} facets typical of Pt nanoparticles.

That a single active-site motif, the isolated monomer, emerges from two opposite structural regimes, and that its abundance varies systematically with global composition, shows that the surface ensemble distribution is a tunable property of the alloy, offering a concrete handle for designing the active-site geometry of Ga--Pt catalysts. Notably, the monomeric surface Pt regime extends well beyond the dilute compositions of conventional SCALMS, which typically contain a few at.\% Pt~\cite{Bauer2019, Raman2021, Egger2025}. Even at Ga$_{70}$Pt$_{30}$, 85\% of surface Pt ensembles are isolated monomers (Fig.~\ref{fig:surface}a), and because the surface Pt population grows with global Pt content, the coverage of exposed single-Pt sites in 2.1~nm particles rises nearly 50-fold, from $0.003$~ML at Ga$_{90}$Pt$_{10}$, where segregation leaves almost all Pt below the surface, to $0.14$~ML at Ga$_{70}$Pt$_{30}$. At the same time, the surface shells at both these compositions are already diffusive well below the 773~K operating temperature (Fig.~\ref{fig:melting}a). Isolated Pt sites hosted in a dynamic, liquid-like interface are the combination to which the performance of SCALMS is attributed. Our results therefore suggest that at this scale, segregation and finite-size effects may sustain SCALMS-like surfaces at substantially higher Pt loadings than the ones usually encountered in Ga--Pt SCALMS, with the Pt-enriched interior acting as a potential reservoir for additional surface sites.

\subsection{Stability and Dynamics of Ga Sites in Pt-Rich NPs}

In Pt-rich NPs, the surface organizes into well-defined, faceted Pt domains, against which the minority Ga atoms stand out as protruding, undercoordinated monomers. To characterize these sites, we track individual surface Ga atoms and their local environments over nanosecond timescales. Ga monomers are dynamically labile: they intermittently pop out of the Pt facet, become highly mobile, and migrate across the surface before re-anchoring elsewhere. This protrusion of Ga while Pt stays locked in the surface facets echoes the surface elevation of Ga seen in single-Pt-doped Ga nanoparticles~\cite{Lambie2023}. Our long-timescale MLFF simulations elucidate this as a dynamic process --- the Ga monomers detach, migrate, and re-anchor when elevated on a Pt-rich facet, and the stability of these sites is directly tied to their local coordination environment.

Fig.~\ref{fig:surface}c tracks the coordination number (CN) and neighbor stability (the Jaccard index between successive neighbor lists 1~ps apart, see Methods section~\ref{methods:surface_analysis}) of the three surface Ga atoms highlighted in the snapshots of Fig.~\ref{fig:surface}d. The atoms shown in pink and blue retain a stable local environment throughout the 1-ns interval, while the third (in red) undergoes repeated episodes of high mobility, its coordination dropping sharply as it migrates before settling into a new site. Comparing the trajectories identifies a clear geometric stability criterion: a Ga atom remains anchored when it sits in a five- or six-fold Pt pocket on the facet with an additional Pt atom directly beneath it (CN~$\geq 5$), whereas once the coordination falls below five the site becomes unstable and the Ga atom detaches and diffuses across the surface.

The emergent picture is of a rigid Pt scaffold hosting a small population of dynamical Ga monomers: mobile enough to hop between surface environments, yet repeatedly returning to the same undercoordinated geometry.

\section{Conclusion}

Combining Bayesian active learning in FLARE with an Allegro equivariant force field, we resolved the structure of Ga--Pt nanoparticles across the full composition range and three sizes at \textit{ab initio} accuracy and ML--MD timescales. A single organizing principle emerges: every composition and size adopts a radial segregation profile, with a Pt-enriched core beneath a Ga-rich surface. This profile follows from the interplay of surface energy, mixing enthalpy, configurational entropy, and the finite atomic reservoir of the particle.
The species segregation indicates a departure of the local nano-scale phase behavior of the nanoparticles from their expected bulk behavior at the same global composition. In Ga$_{40}$Pt$_{60}$, core enrichment crosses a bulk phase boundary, stabilizing GaPt$_2$ instead of bulk-predicted Ga$_3$Pt$_5$ at 2.7~nm, with recovery toward the bulk phase at 3.8~nm. In Ga-rich nanoparticles, atoms in the outer shells become diffusive at temperatures up to 240~K lower than the atoms in the core, and far below the bulk liquidus. At the surface, Pt remains predominantly isolated in monomeric form within a liquid-like Ga-rich shell up to 30~at.\% Pt.

One consequence of our findings for SCALMS design stands out. SCALMS are typically operated at Pt contents of a few at.\%, chosen so that the alloy is fully liquid under reaction conditions, which is thought to underpin their high propene selectivity and their resistance to coking~\cite{Taccardi2017, Raman2021}. At higher loadings, Pt-rich solid phases are observed in working catalysts \cite{Carl2024} and are associated with reduced Pt utilization~\cite{Egger2025}. Our results suggest that this constraint may not apply to alloy nanoparticles with a Ga-rich global composition. At $\sim$2~nm, Ga$_{90}$Pt$_{10}$ particles are fully diffusive well below the 773~K operating temperature. At Ga$_{70}$Pt$_{30}$ and 2.1~nm, 85\% of surface Pt ensembles remain isolated monomers, with roughly fifty times the single-site coverage of Ga$_{90}$Pt$_{10}$; this fraction rises to 89\% at 2.7~nm (Table~\ref{SI:tab:pt_monomers}), and even the innermost shell of 2.7~nm particles becomes diffusive above $\sim$570~K. Conversely, the Pt-rich stoichiometries ($\ge$60~at.\% Pt) are predicted here to be solid and deficient in monomeric Pt on the surface (Fig.~\ref{fig:core_structure}, Table~\ref{SI:tab:pt_monomers}), consistent with the experimental picture. Ga--Pt particles of 1--1.5~nm are already accessible through surface organometallic chemistry~\cite{Brack2023, Searles2018}, and comparing their Pt-specific propane dehydrogenation activity across Pt loadings at fixed size would directly test whether SCALMS-type behavior persists to tens of at.\% Pt at the nanoscale.
The predictions of this study concern isolated nanoparticles simulated in vacuum. Adsorbates, oxide shells, and supports are expected to modulate the profiles reported here, which motivates extending this framework to reactive environments in the future. More broadly, our results identify particle size, alongside composition, as an independent design variable for liquid-metal catalysts.

\section{Methods}
\label{sec:method}
\subsection{Data Set Construction}
\label{subsec:database}
To construct the training set, we employed the active learning module of the FLARE code \cite{Vandermause2020}, where we input various DFT-sized atomic structures of Ga, Pt, and GaPt (see SI Section~\ref{SI:training_dataset}). The active learning framework has been described in detail elsewhere \cite{Vandermause2020}. The energies, forces, and stresses of the input atomic structures were initially computed using DFT at the PBE-D3 level, from which a set of sparse atomic environments were added to the GP, and the active learning loop was then allowed to continue in autonomous fashion. DFT was called whenever the predicted force uncertainty of any atom exceeded an absolute threshold of 0.05~eV/\AA{} for multi-component Ga--Pt systems and 0.01~eV/\AA{} for single-component systems. In all cases the sparse-environment addition threshold was 20\% of the DFT-call threshold. Ultimately, 3375 frames containing between 12 and 147 atoms were collected and used to train the production Allegro MLFF. To better sample chemical ordering, roughly half of the active learning trajectories supplemented MD with Monte-Carlo Ga$\leftrightarrow$Pt identity-exchange moves, which contributed 1491 of these frames (see SI Section~\ref{SI:mcmd}).

\subsection{Allegro Force Field Training}
\label{subsec:mlff}
The Allegro equivariant neural network force field~\cite{Musaelian2023} was trained on the dataset described in Section~\ref{subsec:database}. Eight models were trained over a grid of cutoff radius ($r_{\max} = 4, 6, 8$~\AA) and maximum tensor rank ($l_{\max} = 2, 4, 6$), with the exclusion of the $r_{\max} = 8, l_{\max} = 6$ combination, at fixed tensor width. We selected $r_{\max} = 6$~\AA{} with $l_{\max} = 4$ as the production model, the grid point that best balances accuracy against inference speed. Full training hyperparameters, the architecture grid and the validation of the selected model are given in SI Section~\ref{SI:mlff}.

\subsection{DFT Calculations}
\label{subsec:dft}
All calculations employed the Vienna Ab initio Simulation Package (VASP, v5.4.4) \cite{Kresse1996,Kresse1996a} with projector-augmented wave pseudopotentials~\cite{Blochl1994, Joubert1999}.
The energy cut-off of the plane-wave basis set was set to 450~eV, and the tolerance for self-consistency for the electronic steps was set at 10$^{-5}$~eV. Isolated nanoparticles and clusters were sampled at the $\Gamma$ point alone, while periodic bulk cells used a $\Gamma$-centered mesh with \texttt{KSPACING} = 0.1~\AA$^{-1}$. Full parameter settings are given in SI Section~\ref{SI:dft}.

\subsection{Molecular Dynamics Simulations}
\label{subsec:md}
All production MD simulations were performed using LAMMPS~\cite{LAMMPS} with the trained Allegro MLFF. Nanoparticles were placed at the center of a simulation box (box width = 75~\AA~for NPs up to 2.7~nm, 100~\AA~for the 3.8~nm NPs) to isolate each particle from periodic images. The reported nanoparticle diameters are those of a uniform sphere with the same radius of gyration $R_g$ as the atomic positions, $d = 2\sqrt{5/3}\,R_g$, averaged over compositions. Temperature was controlled using a Nosé-Hoover thermostat in the NVT ensemble with a 100~fs damping time. Each simulation followed the protocol described in Section~\ref{results}: heating from 300~K to 773~K at 20~K/ns, equilibration at 773~K for 20~ns, and quenching back to 300~K at 20~K/ns. $\text{Ga}_{90}\text{Pt}_{10}$ and $\text{Ga}_{80}\text{Pt}_{20}$ NPs were further simulated from a starting temperature of 50~K due to the proximity of the bulk Ga melting point to 300~K ($T_\text{melt}^\text{bulk, Ga}$ = 303~K), to correctly capture the onset of diffusive behavior of these compositions.
Equations of motion were integrated using a velocity-Verlet algorithm with a 2~fs timestep.
All compositions and sizes were run in $n = 3$ independent replicates with different random seeds for the initial locations of substituted Pt atoms in the amorphous Ga clusters and initial velocities, from which averages and standard deviations are reported throughout.

\subsection{Structural Analysis}
\label{subsec:structural_analysis}
\subsubsection{Shell Assignment}
Shell assignment was performed using OVITO's surface mesh algorithm~\cite{ovito}, applied iteratively to the remaining interior atoms at each step. We used the Alpha Shape method of the OVITO surface mesh algorithm, with a radius of 2.8 and a smoothing level of 3. The outermost layer of exposed atoms is assigned as shell 0 (surface), the second layer as shell 1 (sub-surface), and the procedure is repeated on the remaining interior to assign successive shell indices to core layers. Shell counts are 3, 4, and 5 for the 1.6, 2.1, and 2.7~nm particles, respectively. This approach ensures consistent shell assignment even when nanoparticles deviate from perfect sphericity, as they often do under thermal fluctuations.
\subsubsection{Polyhedral Template Matching}
\label{methods:ptm}
FCC and HCP crystalline domains were identified using polyhedral template matching (PTM)~\cite{Larsen2016} as implemented in OVITO~\cite{ovito}, using the default RMSD threshold of 0.1.
\subsubsection{Density Unsupervised Classifier Algorithm}
\label{methods:duc}
Ordered domains in the nanoparticle cores were identified with the density unsupervised classifier (DUC)~\cite{Ding2025}, applied to the Ga$_{40}$Pt$_{60}$ nanoparticles at 2.7 and 3.8~nm. Labeled reference data were generated for GaPt, GaPt$_2$, Ga$_3$Pt$_5$, and the three GaPt$_3$ polymorphs (cubic and tetragonal). Unit cells for each phase were downloaded from the Materials Project and relaxed with the trained force field, expanded into supercells of 2000--4000 atoms, and evolved under NPT molecular dynamics at 300~K, well below the bulk melting point of every phase considered, so that the sampled environments carry the thermal disorder of a finite-temperature crystal but retain the order of the specific phase. Frames sampled from these trajectories constitute the labeled set. Every atomic environment, both in the labeled set and in the nanoparticle frames to be classified, is represented by a B2 ACE descriptor~\cite{Drautz2019} built with the same $n_{\max}$, $l_{\max}$, and cutoff radius as the descriptor underlying the FLARE sparse Gaussian process, so that the analysis and the potential describe local structure on the same footing. Classification then proceeds in two steps. Environments are first clustered in descriptor space with no reference to the labels; each resulting cluster is then assigned the phase of the labeled environments that fall within it. A cluster containing no labeled environment is returned as unknown, which is how all surface environments are reported, since the bulk reference set contains none. Cluster merging is governed by a single tunable parameter $Z$, which was set at $Z=2.0$ after a hyperparameter sweep. Further details are given in SI Section~\ref{SI:DUC}.
\subsubsection{Median Squared Displacement Analysis}
Diffusion onset temperatures were determined per shell from the diffusive exponent of atomic displacements. At each temperature along the heating ramp, atoms were assigned to concentric shells by the surface mesh algorithm, with shell membership fixed at the origin frame (Lagrangian). The median squared displacement was computed over lag times from 10 to 150~ps per shell, and the power-law exponent $\alpha$ was extracted as the slope of a linear fit in log-log space, where $\alpha = 1$ indicates diffusive (liquid) behavior and $\alpha = 0$ indicates solid, caged motion. A Boltzmann sigmoid was fit to $\alpha(T)$ for each shell, and the onset temperature $T_{\alpha=0.5}$ was defined as the temperature at which the fitted sigmoid crosses $\alpha = 0.5$. Full details of the sampling protocol, the choice of median over mean, and the sigmoid fitting are given in SI Section~\ref{SI:diffusivity}.

\subsubsection{Surface Analysis}
\label{methods:surface_analysis}
Surface ensembles were identified among the outermost-shell atoms found by the surface mesh, as connected clusters of same-species atoms within 3.5~\AA, a cutoff in the first-minimum region of both the Ga--Ga and Pt--Pt partial RDFs, held fixed for all compositions. Ensemble statistics were averaged over the last 5~ns of the 773~K equilibration, sampled every 10~ps. The monomer fraction of a species is the fraction of its surface ensembles that are single atoms; frames in which that species has no surface atoms do not contribute to it. Single-site Pt coverage is reported in monolayers (ML), defined as the number of isolated surface Pt atoms divided by the total number of surface atoms identified by the surface mesh.
Neighbor stability was quantified via the Jaccard index $J = |A \cap B| / |A \cup B|$ between the neighbor sets $A$ and $B$ of an atom (all neighbors within 3.5~\AA) in consecutive trajectory frames, spaced 1~ps apart; $J = 1$ means an unchanged environment. The coordination number is the size of the same neighbor set. Both are shown as 10~ps rolling means.

\section{Code and Data Availability}

Training data collection and active learning were performed using FLARE (https://github.com/mir-group/flare). The MLFF was trained using Allegro (https://github.com/mir-group/allegro). Electronic structure calculations were performed using VASP (https://www.vasp.at). Simulations were run via LAMMPS (https://lammps.sandia.gov). The unsupervised clustering of local atomic environment descriptors and the clustering characterization were performed with the density unsupervised classifier (https://github.com/mir-group/duc). The implementation of all analysis functions from OVITO is available at https://www.ovito.org/manual/python. The data analysis code and the data underlying all figures are available at https://github.com/mir-group/gapt-scalms.
The trained MLFF and the master training dataset will be made available upon publication. MD trajectories are available from the authors upon request.

\section{Acknowledgments}

We acknowledge Matteo Carli for valuable conversations regarding the application of the density unsupervised classifier methods to our systems of interest. L.Z. was supported by the National Science Foundation Graduate Research Fellowship under Grant No. DGE-2140743 and Grant No. DGE-2630152.
This research used resources of the National Energy Research Scientific Computing Center (NERSC), a U.S. Department of Energy (DOE) Office of Science User Facility supported by the Office of Science of the U.S. DOE under Contract No.~DE-AC02-05CH11231, using NERSC award BES-ERCAP0024206. An award of computer time was provided by the Innovative and Novel Computational Impact on Theory and Experiment (INCITE) program. This research used resources of the Argonne Leadership Computing Facility (ALCF) at Argonne National Laboratory, a U.S. DOE Office of Science User Facility supported by the Office of Science of the U.S. DOE under Contract No.~DE-AC02-06CH11357. Additional computational resources were provided by the FAS Division of Science Research Computing Group at Harvard University. 

\section{Competing Interests}
The authors declare no competing interests.

\section{Correspondence} 
Correspondence and requests for materials should be addressed to L.R. and B.K.

\section{References}
\makeatletter
\def\bibfont{%
 \normalsize
 \@clubpenalty\clubpenalty
 \labelsep\z@
}%
\makeatother
\bibliography{SCALMS_BIB}

\clearpage
\onecolumngrid

\renewcommand{\thefigure}{S\arabic{figure}}
\setcounter{figure}{0}
\renewcommand{\thetable}{S\arabic{table}}
\setcounter{table}{0}
\renewcommand{\theequation}{S\arabic{equation}}
\setcounter{equation}{0}
\renewcommand{\thesection}{S\arabic{section}}
\setcounter{section}{0}

\makeatletter
\let\saved@section\section
\def\section{%
  \@startsection
    {section}{1}{\z@}%
    {0.8cm \@plus1ex \@minus .2ex}%
    {0.5cm}%
    {\normalfont\Large\mdseries\centering}%
}%
\makeatother
\section*{Supplementary Information}
\makeatletter\let\section\saved@section\makeatother

\section{Training Dataset Construction}
\label{SI:training_dataset}

\subsection{Seed Structures and Active Learning Campaigns}

The training set was assembled from 
63 independent FLARE on-the-fly (OTF)
active learning runs, each initialized from its own seed structure with an empty
sparse Gaussian process. Runs spanned 21 distinct Ga/Pt compositions in three structural
families: 55-atom nanoparticles, 147-atom nanoparticles, and periodic bulk
intermetallic cells (see Table~\ref{SI:tab:training_systems} below). Nanoparticles were placed in a $35 \times 35 \times 35$~\AA{} cubic box with a single $\Gamma$-point; bulk cells were periodic (see
Section~\ref{SI:dft}).

\subsection{Sparse Gaussian Process and Descriptor}

All runs used an identical sparse GP (SGP) specification:

\begin{tightitemize}
  \item \textbf{Descriptor:} B2 (two- and three-body equivalent power spectrum) with
        $n_{\max} = 8$ radial and $l_{\max} = 4$ angular channels, a Chebyshev radial
        basis and a quadratic cutoff function.
  \item \textbf{Cutoff:} 6.0~\AA.
  \item \textbf{Kernel:} normalized dot product with power 2 and initial signal
        variance $\sigma = 3$.
  \item \textbf{Noise hyperparameters:} 0.1~eV (energy), 0.15~eV~\AA$^{-1}$ (forces),
        0.005~eV~\AA$^{-3}$ (stress). Energies, forces and stresses were used
        as training targets.
  \item \textbf{Hyperparameter optimization:} L-BFGS, maximum 200 iterations, retrained
        between the 10th and 20th DFT call; $K_{uu}$ jitter $10^{-8}$.
\end{tightitemize}

\subsection{Active Learning Thresholds}
\label{SI:thresholds}

DFT was called whenever the maximum predicted force uncertainty over any atom in
the current frame exceeded a threshold $\sigma_\mathrm{DFT}$. Following a DFT call, every
atom whose individual predicted force uncertainty exceeded a second threshold
$\sigma_\mathrm{add}$ was added to the sparse set; the number of environments added per
call was uncapped. Both thresholds are absolute predicted force uncertainties with units
of eV~\AA$^{-1}$, and $\sigma_\mathrm{add} = 0.2\,\sigma_\mathrm{DFT}$ in every
run. The values used in each active learning campaign are listed in
Table~\ref{SI:tab:thresholds}.

\begin{table}[htbp]
\centering
\caption{Active learning thresholds. Both quantities are absolute per-atom predicted
force uncertainties in eV~\AA$^{-1}$.}
\label{SI:tab:thresholds}
\begin{tabular}{lrrrrr}
\hline
System class & $\sigma_\mathrm{DFT}$ & $\sigma_\mathrm{add}$ & Ratio & Runs & $N_\mathrm{frames}$ \\
\hline
Multi-component (Ga--Pt)      & 0.05  & 0.01   & 20\% & 50 & 3123 \\
Single-component (Ga, Pt)     & 0.01  & 0.002  & 20\% & 11 &  181 \\
Single-component, bulk Ga     & 0.001 & 0.0002 & 20\% &  2 &   71 \\
\hline
\textbf{Total}                &       &        &      & 63 & \textbf{3375} \\
\hline
\end{tabular}
\end{table}

Two bulk Ga runs used a tighter threshold of 0.001~eV~\AA$^{-1}$; these supplied 71 of
the 78 bulk-Ga frames in the final dataset. Across all runs, 4384 DFT single-point
calculations were performed, of which 3375 frames were retained for training.

\subsection{Active Learning Molecular Dynamics}

Active learning trajectories were propagated with LAMMPS driven through FLARE's Python
interface, using a 1~fs timestep and a trajectory length of $10^6$ steps;
predicted uncertainties were evaluated every 5 steps. Seed structures were perturbed by
random displacements of 0.1~\AA{} and initial velocities were assigned at the target
temperature. Nanoparticles were propagated in the NVT ensemble with a Nos\'e--Hoover
thermostat (damping $100\,\delta t$) and periodic removal of linear and angular
center-of-mass drift. Bulk cells were propagated in the isotropic NPT ensemble
(barostat damping $1000\,\delta t$).

\subsection{Hybrid Monte-Carlo MD Species-Swap Sampling}
\label{SI:mcmd}

To sample chemical ordering in addition to atomic configuration, roughly half of the runs
supplemented MD with Monte-Carlo Ga$\leftrightarrow$Pt identity-exchange moves (LAMMPS
\texttt{fix atom/swap}). These hybrid runs contributed 1491 of the 3375 frames.

\subsection{Final Dataset Composition}

The final training set comprises 3375 frames containing between 12 and 147 atoms across
21 distinct Ga/Pt compositions.
Each frame carries a total energy, per-atom forces, and the stress tensor. By structural
family: 1597 frames from 55-atom nanoparticles, 1107 from 147-atom nanoparticles, and 671
from periodic bulk cells.

\begin{table}[htbp]
\centering
\begin{tabular}{llrrr}
\hline
Composition & Family & $T$ (K) & Ensemble & $N_\mathrm{frames}$ \\
\hline
Ga$_{42}$Pt$_{13}$  & 55-atom NP  & 725 / 1000  & NVT & 414 \\
Ga$_{13}$Pt$_{42}$  & 55-atom NP  & 1675        & NVT & 411 \\
Ga$_{48}$Pt$_{7}$   & 55-atom NP  & 529 / 1000  & NVT & 404 \\
Ga$_{23}$Pt$_{32}$  & 55-atom NP  & 1347        & NVT & 286 \\
Ga$_{132}$Pt$_{15}$ & 147-atom NP & 484 / 1000  & NVT & 266 \\
Ga$_{130}$Pt$_{17}$ & 147-atom NP & 508 / 1000  & NVT & 228 \\
Ga$_{54}$Pt$_{93}$  & 147-atom NP & 1427        & NVT & 197 \\
Ga$_{71}$Pt$_{76}$  & 147-atom NP & 1231        & NVT & 186 \\
Ga$_{93}$Pt$_{54}$  & 147-atom NP & 973         & NVT & 151 \\
Ga$_{8}$Pt$_{16}$   & bulk GaPt$_2$   & 1500        & NPT & 134 \\
Ga$_{8}$Pt$_{4}$    & bulk Ga$_2$Pt   & 900 / 1000  & NPT & 117 \\
Ga$_{40}$Pt$_{8}$   & bulk Ga$_5$Pt   & 600 / 1000  & NPT & 108 \\
Ga$_{4}$Pt$_{12}$   & bulk GaPt$_3$   & 1650        & NPT & 100 \\
Ga$_{32}$            & bulk Ga         & 300 / 1000  & NPT &  78 \\
Ga$_{16}$Pt$_{16}$  & bulk GaPt       & 1200        & NPT &  61 \\
Ga$_{28}$Pt$_{12}$  & bulk Ga$_7$Pt$_3$ & 840 / 1000 & NPT &  60 \\
Ga$_{55}$            & 55-atom NP  & 300 / 1000  & NVT &  55 \\
Ga$_{147}$           & 147-atom NP & 300 / 1000  & NVT &  47 \\
Pt$_{147}$           & 147-atom NP & 2100        & NVT &  32 \\
Pt$_{55}$            & 55-atom NP  & 2100        & NVT &  27 \\
Pt$_{32}$            & bulk Pt     & 2100        & NPT &  13 \\
\hline
\textbf{Total} & & & & \textbf{3375} \\
\hline
\end{tabular}
\caption{Systems contributing to the final training set. $T$ is the target temperature of the thermostat used to propagate each active-learning trajectory, and $N_\mathrm{frames}$ is the number of DFT-labeled frames entering the final training set.}
\label{SI:tab:training_systems}
\end{table}

\subsection{Data Partitioning}

The 3375 frames were partitioned into 3038 training and 337 validation frames by a
random split with seed 123456 (\texttt{train\_val\_split:random},
\texttt{dataset\_seed:123456}). The realized split is reproducible from the stated seed.
No held-out test set was used; model generalization was instead assessed by physical validation tests: comparisons with DFT for (1) convex hull recovery as shown in Fig.~\ref{fig:SI_hull}, and (2) energy vs cell volume evaluations, as shown below in Fig.~\ref{fig:SI_evv}. 

\section{Allegro Model Training}
\label{SI:mlff}

\subsection{Architecture Selection}

Eight models were trained on the dataset described in Section~\ref{SI:training_dataset} over a grid of cutoff radius
($r_{\max} = 4, 6, 8$~\AA) and maximum tensor rank ($l_{\max} = 2, 4, 6$), with the exclusion of the $r_{\max} = 8, l_{\max} = 6$ combination, at fixed tensor
width. Table~\ref{SI:tab:sweep} reports final validation errors and benchmarked throughput.

\begin{table}[htbp]
\centering
\begin{tabular}{ccccc}
\hline
$r_{\max}$ & $l_{\max}$ & Force MAE        & Energy MAE            & Throughput \\
(\AA)      &            & (meV~\AA$^{-1}$) & (meV~atom$^{-1}$)     & (ns/day)   \\
\hline
4          & 2          & 95.5             & 4.35                  & 20.04      \\
4          & 4          & 91.3             & 4.20                  & 11.63      \\
4          & 6          & 91.4             & 4.27                  & 3.87       \\
6          & 2          & 78.3             & 2.60                  & 7.33       \\
\textbf{6} & \textbf{4} & \textbf{72.8}    & \textbf{2.39}         & \textbf{3.59} \\
6          & 6          & 70.8             & 2.24                  & 1.29       \\
8          & 2          & 76.2             & 2.56                  & 3.58       \\
8          & 4          & 71.2             & 2.25                  & 1.79       \\
\hline
\end{tabular}
\caption{Validation errors and benchmarked throughput across the architecture grid.
Throughput was measured on a 576-atom Ga$_{50}$Pt$_{50}$ supercell running NVT molecular
dynamics at 300~K with a 1~fs timestep on a single NVIDIA A100 40~GB card. The
production model is shown in bold.}
\label{SI:tab:sweep}
\end{table}

The $r_{\max} = 6$~\AA, $l_{\max} = 4$ model was selected as the production potential, attaining a force mean absolute error of
72.8~meV~\AA$^{-1}$, and a per-atom energy MAE of
2.39~meV~atom$^{-1}$.
While $l_{\max} = 6$ reduces the force MAE by a further 2.0~meV~\AA$^{-1}$ (2.8\%
relative), it does so at 2.8 times lower throughput; and increasing
$r_{\max}$ to 8~\AA{} at fixed $l_{\max}$ yields a 2.2\% improvement while increasing the
neighbor count per atom by a factor of $(8/6)^3 \approx 2.4$, halving the achievable simulation rate. The selected model therefore sits at the accuracy-per-cost optimum of the grid.

\clearpage
\subsection{Model Validation}

\begin{figure}[htbp]
\centering
\includegraphics[width=\textwidth]{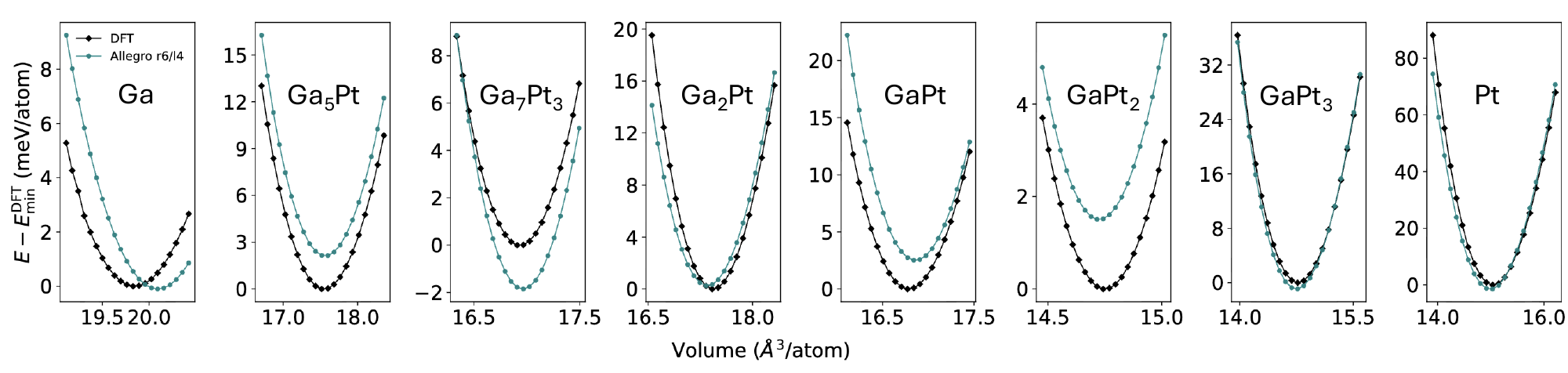}
\caption{Energy--volume curves for the eight ordered bulk Ga--Pt phases of the training
set, computed with DFT (black diamonds) and with the production Allegro model
($r_{\max} = 6$~\AA, $l_{\max} = 4$; teal circles). Energies are given per atom
relative to the lowest DFT point of each phase, in meV~atom$^{-1}$. Each curve is obtained by
isotropically scaling the DFT-relaxed cell, so the DFT equilibrium volume coincides with
the unscaled cell by construction. Panels run in order of increasing Pt content, from
pure Ga to pure Pt. The model reproduces the
equilibrium volume and the curvature about the minimum for every phase, deviating from
DFT by 2.1~meV~atom$^{-1}$ on average across all phases and volumes. The largest single
deviation is 13.7~meV~atom$^{-1}$, at the most compressed volume of the Pt equation of
state.}
\label{fig:SI_evv}
\end{figure}

The production model was validated against DFT on the equations of state of the
ordered bulk Ga--Pt phases, which probe the curvature of the potential energy surface
away from the equilibrium geometries seen in training (Fig.~\ref{fig:SI_evv}).

\begin{figure}[htbp]
\centering
\includegraphics[width=0.65\textwidth]{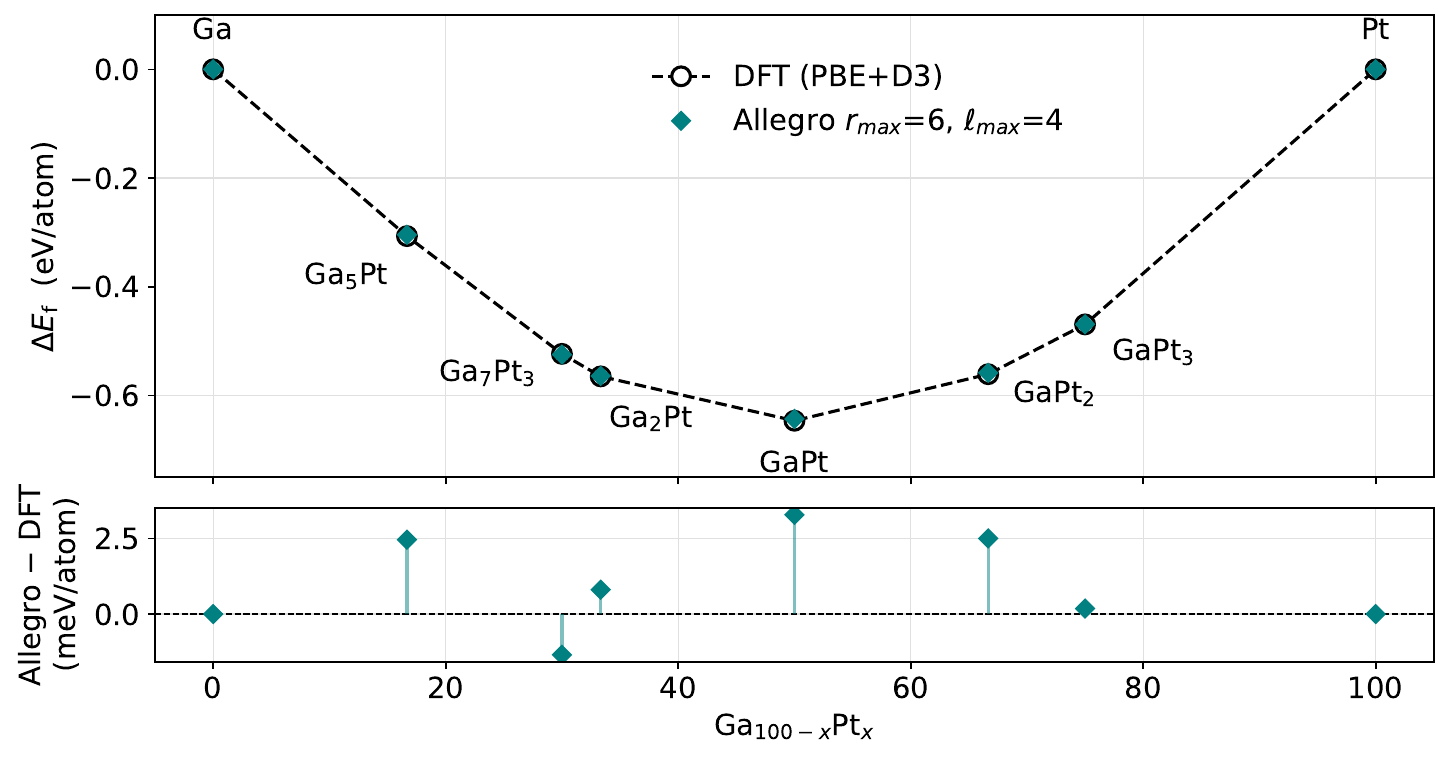}
\caption{Formation energies of the ordered bulk Ga--Pt phases from DFT (PBE+D3, open
circles) and from the production Allegro model ($r_{\max} = 6$~\AA, $l_{\max} = 4$; teal
diamonds), with the signed residual below. The model reproduces the formation energies of these phases to within 3.5~meV~atom$^{-1}$.}
\label{fig:SI_hull}
\end{figure}

\section{Density Functional Theory Calculations}
\label{SI:dft}

All reference calculations used VASP 5.4.4 with PBE exchange--correlation and
Grimme's D3 dispersion correction with zero damping (\texttt{IVDW = 11}). Structures
were evaluated as single points (\texttt{NSW = 0}), yielding the total energy, atomic
forces and stress tensor used as training targets.

Nanoparticle and periodic bulk calculations shared a common parameter set: a 450~eV
plane-wave cutoff (\texttt{ENCUT}), an electronic convergence criterion of
$10^{-5}$~eV (\texttt{EDIFF}), \texttt{PREC = accurate}, and the RMM-DIIS algorithm
(\texttt{ALGO = Very\_Fast}) with up to 1000 electronic steps and a minimum of five.
Occupancies were smeared by the Methfessel--Paxton scheme of order $N = 1$ with
$\sigma = 0.20$~eV, and all calculations were non-spin-polarized
(\texttt{ISPIN = 1}). Projectors were evaluated in real space
(\texttt{LREAL = Auto}) and the charge density was mixed by the Broyden scheme with
\texttt{AMIX = 0.4} and \texttt{BMIX = 1.0}. VASP defaults were retained for
aspherical corrections (\texttt{LASPH = .FALSE.}), the additional support grid
(\texttt{ADDGRID = .FALSE.}) and symmetry (\texttt{ISYM = 2}).

The two families of calculations differ only in Brillouin-zone sampling: isolated
nanoparticles and clusters were evaluated at the $\Gamma$ point alone, while periodic
bulk cells used a $\Gamma$-centered mesh with \texttt{KSPACING} = 0.1~\AA$^{-1}$.

\subsection{PAW Potentials}

Projector-augmented wave potentials were taken from the VASP 5.4.1 distribution:
\texttt{PAW\_PBE Ga\_d 06Jul2010} (13 valence electrons, including the semicore
$3d$ states) and \texttt{PAW\_PBE Pt 04Feb2005} (10 valence electrons).

\subsection{D3 Dispersion Parameters}

The zero-damping D3 correction (revision \texttt{DFTD3 V3.0 Rev 1}, PBE
parameterization) used $s_6 = 1.0000$, $s_8 = 0.7220$, $s_{r,6} = 1.2170$,
$\alpha_6 = 14.0$, and $\alpha_8 = 16.0$, with a pairwise cutoff of 50.2~\AA{} and a coordination-number cutoff of 21.2~\AA.

\section{Density Unsupervised Classifier Algorithm}
\label{SI:DUC}
\subsection{Labeled Data}

Labeled data consisted of atomic environments from frames every 300~ps from 2.5~ns MD trajectories of six bulk Ga--Pt phases: GaPt, GaPt$_2$, Ga$_3$Pt$_5$, cubic GaPt$_3$, and two tetragonal GaPt$_3$ polymorphs. The bulk MD trajectories were evolved at 300~K. The two tetragonal GaPt$_3$ polymorphs were kept as separate labels and combined only when reporting results.

\subsection{ACE Descriptors and Classifier Hyperparameters}

The descriptors used for classification are B2 Atomic Cluster Expansion (ACE) descriptors with the same hyperparameters used for the FLARE active learning ($n_{\max} = 8, l_{\max} = 4$, and a cutoff radius of 6.0~\AA). The ACE descriptors were constructed using only Ga atoms to more easily discern the phases. The descriptors were rounded to three decimal places before clustering to remove numerical noise.  

The data used for classifying the trajectories consisted of frames every 44~ps during the stable state and ramp-down part of the trajectory. The classification used the Advanced Density Peaks clustering with a smoothing hyperparameter of $Z = 2.0$; higher $Z$ merges clusters together. Values of $Z=1.65, 2.0, 3.0$ were scanned and the highest $Z$ with minimal overlap between labels within cluster cores was chosen. If a labeled reference environment was assigned to the core of a cluster, the Ga atoms corresponding to the atomic environments in that cluster were classified as that reference data's label. 
\section{Diffusivity Analysis}
\label{SI:diffusivity}

\subsection{Fick's Law and Linearization}
\label{SI:ficks_law}

The classical Einstein--Smoluchowski relation for a particle undergoing Brownian diffusion in three dimensions reads
\begin{equation}
    \langle r^2(\tau) \rangle = 6D\tau,
\end{equation}
where $\langle r^2(\tau) \rangle$ is the mean squared displacement at interval time $\tau$ and $D$ is the diffusion coefficient. In the general case, anomalous diffusion obeys the power law
\begin{equation}
    \langle r^2(\tau) \rangle \propto \tau^{\alpha},
    \label{eq:msd_powerlaw}
\end{equation}
where $\alpha = 1$ recovers Fickian diffusion, $\alpha < 1$ characterizes subdiffusion (caged, solid-like motion), and $\alpha > 1$ characterizes superdiffusion. Taking the logarithm of both sides of Eq.~\ref{eq:msd_powerlaw},
\begin{equation}
    \log \langle r^2(\tau) \rangle = \alpha \log(\tau) + \mathrm{const},
\end{equation}
which makes $\alpha$ directly accessible as the slope of a log-log plot of displacement versus lag time. A slope approaching unity therefore provides a model-independent criterion for the onset of diffusive behavior without requiring an explicit fit of $D$.

\subsection{Median Squared Displacement Analysis}
\label{SI:MSD_Analysis}

We compute the median squared displacement (MedSD) to suppress the influence of a few highly mobile atoms that may disproportionately inflate the average. This is particularly important for the small inner shells, where a single outlier can dominate the mean.

The median and mean squared displacement differ by a constant factor, $\mathrm{med}(\chi^2_3)/\langle\chi^2_3\rangle = 2.366/3 \approx 0.79$ for the Gaussian propagator of Fickian diffusion. In log-log space this is a vertical offset, so the exponent $\alpha$ of Eq.~\ref{eq:msd_powerlaw} is unchanged. Departures from that ideal propagator, such as the anisotropy near a free surface, change the factor but not $\alpha$, provided it stays $\tau$-independent across the fitting window. Finite-size effects would cause MedSD($\tau$) to plateau once displacements approach the particle dimension; over the fitted lag times this does not occur, since even at 750~K the surface rms displacement at $\tau = 150$~ps (about 8~\AA) remains well below the radius of the 2.7~nm particle.

At 25~K intervals along the heating ramp we take a 250-ps window, with snapshots every 5~ps assigned to shells by the surface mesh. For lag times $\tau$ from 10 to 150~ps, MedSD($\tau$) of a shell is the median of $|\mathbf{r}_i(t + \tau) - \mathbf{r}_i(t)|^2$ over all atoms $i$ in that shell at time $t$ and all reference times $t$ in the window, and $\alpha$ is its log-log slope.

\subsection{Boltzmann Fitting of Diffusivity Onset}
\label{SI:boltzmann_fitting}
Due to the finite-size effects and structural disorder inherent to Ga--Pt nanoparticles, traditional thermodynamic indicators fail to show a sharp, first-order melting transition. Instead, the layers exhibit a gradual, glassy, and heterogeneous thermal transition. To objectively quantify the onset of diffusivity within individual spatial layers, we tracked the temperature dependence of the anomalous diffusion exponent (\(\alpha \)). Because \(\alpha \) is physically bounded by the localized solid state (\(\alpha \approx 0\)) and the fully fluid state (\(\alpha \approx 1\)), we modeled the continuous transition using a Boltzmann sigmoidal fit.

\begin{figure}[p]
\centering
\includegraphics[width=\textwidth,height=0.86\textheight,keepaspectratio]%
  {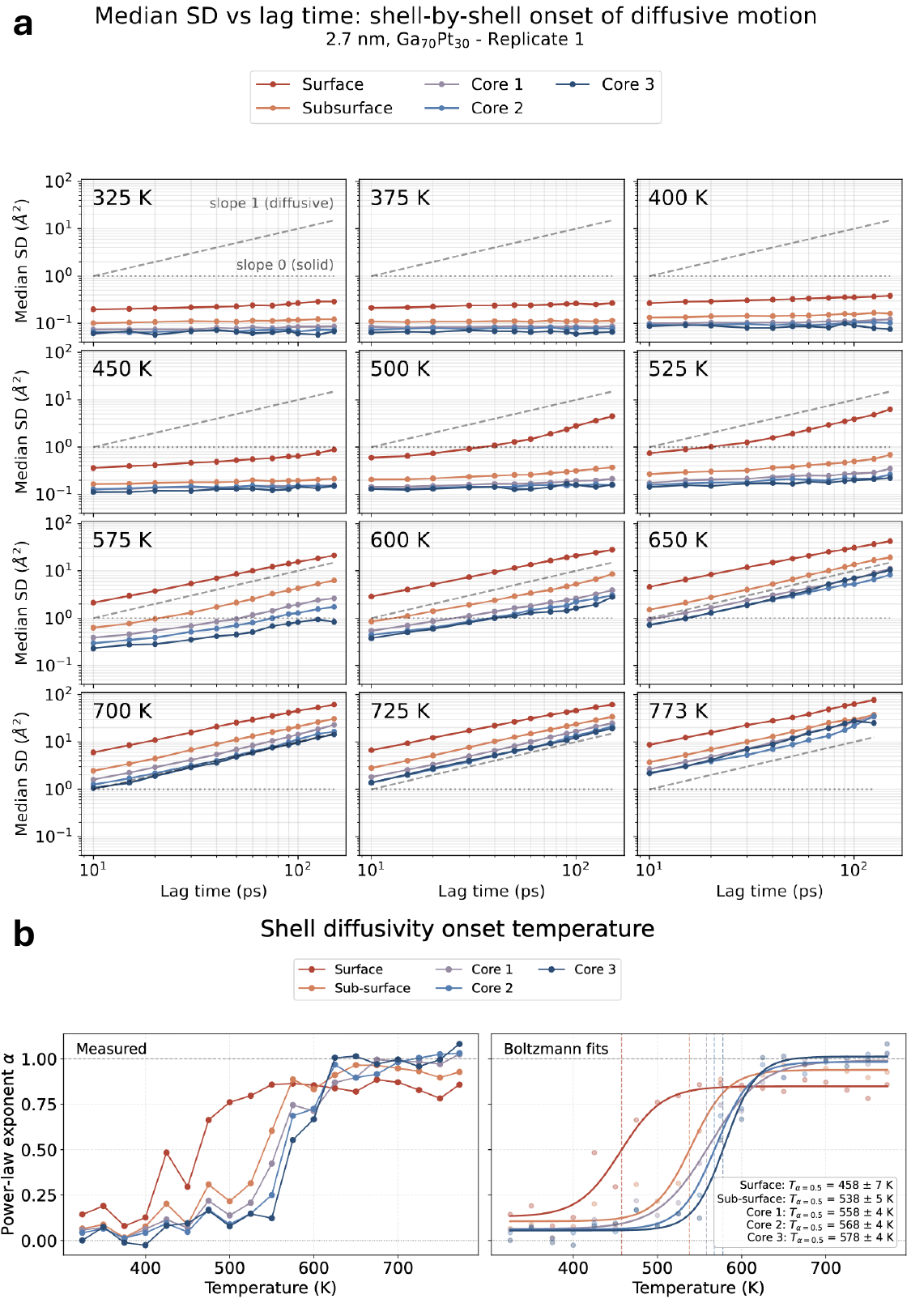}
\caption{Shell-resolved onset of diffusive motion in a 2.7~nm
Ga$_{70}$Pt$_{30}$ nanoparticle (replicate 1).
\textbf{(a)} Median squared displacement against lag time for each of the five
concentric shells, at temperatures from 325 to 773~K along the heating ramp.
Dashed guides mark slope 1 (Fickian diffusion) and slope 0 (caged, solid-like
motion); each shell crosses from the latter towards the former as the particle
is heated.
\textbf{(b)} Power-law exponent $\alpha$ against temperature for each shell,
measured (left) and fitted to the Boltzmann sigmoid of Eq.~\ref{eq:boltzmann}
(right). The fitted onset temperatures increase monotonically from the surface
inwards, from $458 \pm 7$~K at shell 0 to $578 \pm 4$~K at the core.}
\label{fig:SI_boltzmann}
\end{figure}

To extract a shell- and composition-resolved onset temperature for diffusive behavior, we compute $\alpha(T)$ across successive trajectory windows along the heating ramp. The resulting $\alpha(T)$ curve follows a sigmoidal transition from a low-temperature, solid-like plateau ($\alpha \approx \alpha_0 \ll 1$, the caged vibrational regime where displacements are bounded) to a high-temperature, diffusive plateau ($\alpha \approx \alpha_\infty \lesssim 1$; values below unity reflect finite-window effects and residual ballistic contributions at short lag times). We fit this transition to a Boltzmann sigmoid,
\begin{equation}
    \alpha(T) = \frac{\alpha_\infty - \alpha_0}{1 + \exp\!\left(-\dfrac{T - T_0}{w}\right)} + \alpha_0,
    \label{eq:boltzmann}
\end{equation}
where $T_0$ is the inflection point, $w$ is the transition width, and $\alpha_0$, $\alpha_\infty$ are the low- and high-temperature plateaus, respectively. The onset temperature is defined as $T_{\alpha = 0.5}$, the fitted value of the temperature where $\alpha$ crosses 0.5. The fit bounds $T_0$ below by the starting temperature of the heating run (50~K for Ga$_{90}$Pt$_{10}$ and Ga$_{80}$Pt$_{20}$, 300~K otherwise). The uncertainty of each $T_{\alpha=0.5}$ is the standard deviation of the crossing over 20,000 parameter sets drawn from the full covariance matrix of the fit; for the replicate means of Fig.~\ref{fig:melting}a it is the larger of the standard error of the mean and the propagated fit uncertainties. Representative fits are shown in Fig.~\ref{fig:SI_boltzmann}. 

\subsection{Lindemann Criterion}
\label{SI:lindemann}
\begin{figure}[t]
\centering
\includegraphics[width=\textwidth]{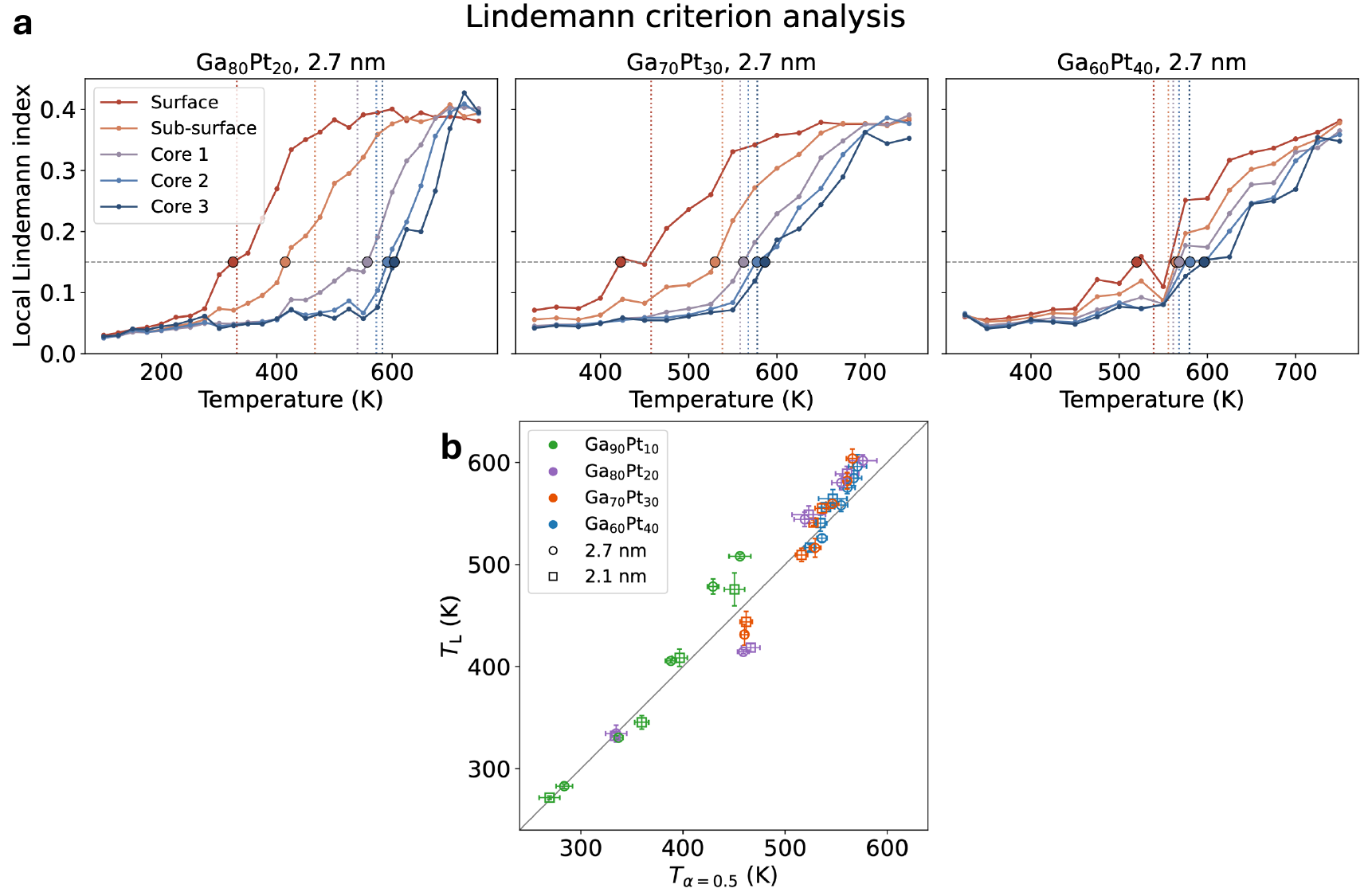}
\caption{Shell-resolved Lindemann check of the diffusion onsets.
\textbf{(a)} Median local Lindemann index per shell versus temperature for 2.7~nm Ga$_{80}$Pt$_{20}$, Ga$_{70}$Pt$_{30}$ and Ga$_{60}$Pt$_{40}$ nanoparticles (replicate 1; Ga$_{70}$Pt$_{30}$ is the same trajectory shown in Fig.~\ref{fig:SI_boltzmann}). Filled circles mark $T_\mathrm{L}$, where each curve first crosses the 0.15 threshold (dashed line); vertical dotted lines mark  $T_{\alpha=0.5}$ of each shell obtained with the Boltzmann fitting of the diffusion method in the same run. \textbf{(b)} $T_\mathrm{L}$ versus $T_{\alpha=0.5}$ for every shell, composition and size of Fig.~\ref{fig:melting}a. Each point is one shell, averaged over three replicates. Error bars are the standard error of the mean of $T_\mathrm{L}$ over three replicates in the y-direction, and the uncertainties of Fig.~\ref{fig:melting}a in the x-direction; the solid line is $T_\mathrm{L} = T_{\alpha=0.5}$.} 
\label{fig:SI_lindemann}
\end{figure}

As a check on the diffusion onset temperatures obtained with the Boltzmann fits, we computed a shell-resolved local Lindemann index along the same heating runs and in the same 250-ps windows. For each atom $i$, $\delta_i = \langle\sigma(r_{ij}) / \langle r_{ij} \rangle \rangle_j$, where $r_{ij}$ is its distance to a neighbor $j$ within 3.5~\AA{} at the start of the window. The standard deviation $\sigma$ and average $\langle\cdot\rangle$ are taken over the window. Atoms are assigned to the shell they occupy at the start of the window. We define the transition temperature $T_\mathrm{L}$ of a shell as the temperature at which its median $\delta_i$ first crosses 0.15, linearly interpolated between sampled temperatures (Fig.~\ref{fig:SI_lindemann}a). Across all shells, sizes and compositions, $T_\mathrm{L}$ follows $T_{\alpha=0.5}$ closely (correlation $r = 0.975$, with a mean deviation of 19~K from the values reported in Fig.~\ref{fig:SI_lindemann}b). The absolute value of $T_\mathrm{L}$ depends on the threshold chosen and window length, but the correlation, the shell ordering and the trends with composition and size do not.

\section{Surface Ensemble Statistics}
\label{SI:surface_ensembles}

Table~\ref{SI:tab:pt_monomers} reports the Pt monomer fraction for all three nanoparticle
sizes. The monomeric regime broadens with size at every intermediate composition: at
Ga$_{70}$Pt$_{30}$ the fraction rises from 76.3\% at 1.6~nm to 84.8\% at 2.1~nm and 89.1\%
at 2.7~nm, and at Ga$_{40}$Pt$_{60}$ it more than triples across the same range, from 6.7\%
to 23.7\%. Larger particles therefore sustain isolated Pt sites to higher Pt loadings. Below
20~at.\% Pt and above 70~at.\% Pt the three sizes agree to within a few percent, the surface
being almost purely monomeric in the first limit and coalesced into a few extended ensembles in the second.

\begin{table}[htbp]
\centering
\begin{tabular}{lccc}
\hline
Composition        & 1.6~nm          & 2.1~nm          & 2.7~nm          \\
                   & (129 atoms)     & (303 atoms)     & (597 atoms)     \\
\hline
Ga$_{90}$Pt$_{10}$ & 99.8 $\pm$ 0.2  & 99.8 $\pm$ 0.3  & 100.0 $\pm$ 0.0 \\
Ga$_{80}$Pt$_{20}$ & 93.5 $\pm$ 0.2  & 96.9 $\pm$ 0.4  & 98.5 $\pm$ 0.0  \\
Ga$_{70}$Pt$_{30}$ & 76.3 $\pm$ 0.4  & 84.8 $\pm$ 0.3  & 89.1 $\pm$ 0.5  \\
Ga$_{60}$Pt$_{40}$ & 53.9 $\pm$ 0.3  & 59.5 $\pm$ 0.0  & 66.4 $\pm$ 0.1  \\
Ga$_{50}$Pt$_{50}$ & 35.6 $\pm$ 1.8  & 39.0 $\pm$ 0.9  & 38.8 $\pm$ 0.5  \\
Ga$_{40}$Pt$_{60}$ &  6.7 $\pm$ 0.5  & 13.3 $\pm$ 0.9  & 23.7 $\pm$ 3.1  \\
Ga$_{30}$Pt$_{70}$ &  0.5 $\pm$ 0.2  &  1.1 $\pm$ 0.3  &  4.7 $\pm$ 1.9  \\
Ga$_{20}$Pt$_{80}$ &  0.0 $\pm$ 0.1  &  0.1 $\pm$ 0.1  &  0.2 $\pm$ 0.2  \\
Ga$_{10}$Pt$_{90}$ &  0.0 $\pm$ 0.0  &  0.0 $\pm$ 0.0  &  0.0 $\pm$ 0.1  \\
\hline
\end{tabular}
\caption{Percentage of surface Pt ensembles that are isolated monomers, by composition and
nanoparticle size. Surface Pt ensembles are connected clusters of surface Pt atoms within
3.5~\AA{} among the outermost-shell atoms identified by the surface mesh, and the monomer
percentage is the number of single-atom ensembles divided by the total number of Pt
ensembles. Values are averaged over the last 5~ns of the 773~K equilibration, sampled every
10~ps; frames in which no surface Pt is present do not contribute, which at
Ga$_{90}$Pt$_{10}$ excludes roughly 60\% of frames. Each replicate is time-averaged first,
and the uncertainty is the sample standard deviation. The 2.1~nm column is the Pt series plotted in Fig.~\ref{fig:surface}a.}
\label{SI:tab:pt_monomers}
\end{table}

\clearpage

\end{document}